# What is stable in a single ECG recording? Channel-level instability of heart-rate variability and of learned representations in three simultaneous ECG channels

Martin G. Frasch[1,2,3,*], Marlene J. E. Mayer[4], Clara Becker[4], Peter Zimmermann[4], Camilla Zelgert[4], Marta C. Antonelli[5,6], Silvia M. Lobmaier[4]

[1]Institute on Human Development and Disability, University of Washington, Seattle, WA, USA
[2]JoyBeat Medical, Inc., Seattle, WA, USA
[3]Health Stream Analytics, LLC, Seattle, WA, USA
[4]Department of Obstetrics and Gynaecology, TUM University Hospital, Technical University of Munich, Munich, Germany
[5]Technical University of Munich; Institute for Advanced Study, Garching, Germany
[6]Instituto de Biología Celular y Neurociencia “Prof. Eduardo De Robertis”, Facultad de Medicina, Universidad de Buenos Aires, Argentina

*Corresponding author: Martin G. Frasch, mfrasch@uw.edu

## Abstract

Pretrained electrocardiogram (ECG) encoders are increasingly used, frozen, on the assumption that one recording yields a stable readout of the individual. We tested this with three simultaneous ECG channels in 44 recordings from 22 pregnant women (one wearable device), scored by a Perceived Stress Scale readout fitted on 144 women of an independent cohort. Heart rate measured from the signal agreed across channels to 0.4 bpm. The learned readout varied by a median of 10.2 of 40 points within one recording, and a nested decomposition placed 96 % of its variance between channels and 4 % between women (intraclass correlation 0.042). Much of the channel variance is a fixed per-lead offset, but removing it raised the woman’s share only to 0.09–0.12 (upper 95 % bound 0.36). Fitted on the same device, a heart-rate readout was channel-stable (within- to between-recording spread 0.09–0.12), whereas a perceived-stress readout carried no out-of-sample signal: instability tracks how much real signal a readout fits. Heart-rate variability indices were partly unstable, mostly through missed beats; removing intervals that span them lowered the two time-domain indices from 77 % and 88 % to 36 % and 64 % of between-recording spread, and three nonlinear indices gave 28–65 %. Retraining one architecture under nine seeds moved its within-recording spread from 3.4 to 5.6 points, a range that contains the 4.5 of the encoder above, so single checkpoints cannot rank encoders here. On a public acute-stress set (WESAD, 15 subjects, one chest lead), no trained encoder significantly exceeded untrained copies of its own architecture (balanced accuracy 0.68–0.74). All three datasets are small, and both pregnancy cohorts come from one centre. In this cohort and device, the transferred perceived-stress readout was not interchangeable across ECG channels, whereas measured heart rate was far more consistent.

# Introduction

Deep learning on the electrocardiogram (ECG) has moved from diagnosis toward general-purpose physiological inference. Encoders pretrained on millions of recordings are now applied, frozen, to targets they were never trained for — psychological state, metabolic status, drug response — on the premise that large-scale pretraining yields representations carrying more physiology than the handful of interval statistics that constitute conventional heart-rate variability (HRV) analysis.

That premise is almost always evaluated in one way: does the representation predict the target better than HRV features do? This is a poor instrument for the question, for three reasons.

**It confounds representation content with outcome reliability.** A representation can encode a physiological quantity faithfully and still predict an outcome poorly, if the outcome is itself noisily measured. In the companion study (Frasch et al., arXiv:2602.03886v4), four administrations of the reference instrument, the 10-item Perceived Stress Scale (PSS-10; Cohen et al., 1983), in the 22 FELICITy 2 women with ECG (three antenatal, one postpartum) gave a longitudinal consistency, as an intraclass correlation coefficient (ICC(3,1)), of 0.159 (absolute agreement ICC(2,1): 0.118). This low consistency across pregnancy and the postpartum period may reflect true change in perceived stress, measurement error, or both; these data do not identify a contemporaneous reliability ceiling, but they leave a null result there unable to separate an ECG without stress information from a target that changed.

**It confounds content with dimensionality.** An embedding contributes hundreds of features against an HRV panel’s dozens. On cohorts of a few hundred participants, that difference alone moves cross-validated performance in either direction, as we show below where 768 features from a *randomly initialised* network sit at or near the bottom of every FELICITy comparison they enter (on acute stress in the Wearable Stress and Affect Detection dataset, WESAD, §R7, the same architecture untrained has the highest mean, though not significantly above the trained encoder or HRV).

**It is correlational about mechanism.** Reporting that an embedding axis correlates with the standard deviation of normal-to-normal intervals (SDNN) does not establish that the axis responds to variability; rate, morphology and amplitude covary with variability in real recordings.

A fourth problem is logically prior to all of these, and is the one we lead with. Before asking what a representation encodes, one must ask whether its output is stable enough to be a measurement at all. A readout that changes materially when the same signal is acquired from a different electrode pair on the same chest, at the same moment, cannot be a property of the person — whatever it correlates with in aggregate. Multi-channel acquisition makes this directly testable, and it is almost never reported: the convention is to select one channel by a quality criterion and report the result.

The motivating context is a broad negative result, reported in full in the companion paper (Frasch et al., arXiv:2602.03886v4): across 94 analysis arms and 21 architectures on two pregnancy cohorts, no representation of the maternal, fetal or abdominal ECG discriminated moderate-to-high perceived stress above an area under the receiver-operating-characteristic curve (AUC) of 0.604 (FELICITy 1, n 144), and screening-grade discrimination (AUC ≥ 0.70) was formally excluded in all eleven arms tested. That null replaces an earlier near-ceiling result on the same cohort: a self-supervised network pretrained on four public affect datasets reported AUC 0.982 for maternal stress (Sarkar et al., 2021) and 0.969 accuracy on WESAD (Sarkar & Etemad, 2022), both with cross-validation folds drawn within each person’s recording. The same paper evaluates screening operating points at 70–95 % target sensitivity with thresholds chosen inside the training fold: the best arm reached a negative likelihood ratio of 0.48 at 80 % target sensitivity, against 0.86 for an untrained encoder, and no arm’s recalibrated probabilities improved on the prevalence (Brier skill score −0.02 to +0.03). Its scores are only weakly correlated across representations (mean Spearman $\rho$ 0.23 among deep encoders, 0.02 between deep encoders and HRV panels), yet no average or stacked ensemble exceeded the best single arm. A null of that breadth raises a question performance cannot answer: **is the signal absent from the ECG, absent from the representation, or absent from the outcome?**

This paper supplies instruments for that question. We first quantify output stability within a single recording (§R1), test two candidate remedies — quality gating (§R1.4) and a pre-registered training-time regulariser (§R1.5) — then audit representation content four ways (§R2–R6), test whether the readout’s stress content is learned (§R7, an external pre-registered test on acute stress), and close with the methodological requirements each audit imposes — fold-internal projection, matched-tensor verification, threshold-free pruning, and surrogate-based causal intervention.

**Datasets.** Three datasets are used. Channel stability is measured in FELICITy 2: 44 recordings (two antenatal visits) from 22 pregnant women, each with three simultaneous ECG channels recorded by one wearable device. Every readout is fitted, and the representation audit is run, in FELICITy 1: one antenatal abdominal ECG recording from each of 144 pregnant women, from which the maternal ECG was extracted. Acute stress is tested in the public WESAD dataset (Schmidt et al., 2018): chest ECG from 15 adults, 3,265 non-overlapping 10-s windows. Both pregnancy cohorts come from one centre (§M1).

# Results

## R1 A frozen predictor disagrees with itself within a single recording

**Table 1. Stability of a frozen predictor across three simultaneously recorded ECG channels. FELICITy 2, 44 recordings from 22 women; unit = channel within recording,**

**CIs resample women; readout ECGFounder 12-lead, ridge head fitted on FELICITy 1, n 144; target PSS-10, range 0–40. Computed under a pre-registered protocol (dated 21 October 2026). Bold = primary. The secondary column preprocesses the FELICITy 2 recordings exactly as the FELICITy 1 training data were preprocessed (§M3b). Brackets: 95 % woman-cluster bootstrap confidence interval (CI); IQR, interquartile range; SD, standard deviation.**

| Quantity | **primary** | secondary: preprocessed as FELICITy 1 |
| --- | --- | --- |
| Within-recording spread across channels | median **10.2** (IQR 6.5–14.7, maximum 20.4) | median 11.4 (IQR 9.0–17.0, maximum 27.1) |
| Mean within-recording SD across channels | **4.5** | 5.5 |
| Between-recording SD of the selected channel | **5.1** | 6.3 |
| **Self-disagreement as a fraction of between-recording spread** | **90 % [74.6, 121.7]** | 88 % [71.7, 118.6] |
| Outputs falling outside the attainable range | **0.0 %** | 0.0 % |
| Mean predicted score (FELICITy 1 training mean 16.4) | **18.5** | 19.4 |

The effect is visible without statistics (Figure 1A). For one woman at one instant, the predicted score typically differs by **10 of the scale’s 40 points** depending on which electrode pair is analysed, and in the worst case by 20.4. The model’s disagreement with itself is nine-tenths as large as its entire between-recording spread. Preprocessing the test recordings exactly as the training data leaves this essentially unchanged (88 %). No output falls outside the range the target can take, and the mean prediction (18.5) sits near the training mean (16.4). The regression head is unbounded, so out-of-range outputs are possible: under a mis-specified band-pass filter (pass-band about 1.95–156 Hz instead of 0.5–40 Hz; §M3b) 6.1 % of outputs fell outside the range and the mean prediction dropped to 11.0, which shows how far input preprocessing alone moves this readout.

**Every magnitude in §R1 describes one checkpoint.** When a single training recipe was re-run under nine seeds (§R1.5), its readout’s mean within-recording SD on this endpoint ranged from **3.4 to 5.6** and its within ÷ between ratio from 44 % to 80 %. The figures in Tables 1–2b cannot be assumed to be properties of an architecture or recipe: in a 20-epoch recipe, seed alone moves them this far; whether converged foundation models vary as much across seeds is untested; and **comparisons between encoders on this endpoint that use one checkpoint each are not interpretable.** For example, the production SimCLR checkpoint (a contrastive encoder; Chen et al., 2020, §M2) scored on the identical pipeline gives a ratio of 64 % (within 2.84, between 4.45) against this encoder’s 90 %; that gap is no more evidence that the two encoders differ in stability than a near-equality would be evidence that they are alike. What does not depend on the draw is the qualitative finding: in every one of the 30 trained encoders (29 runs of one 20-epoch recipe plus the production SimCLR) scored in §R1.5, as here, channel disagreement is at least two-fifths of between-recording spread (ratio 43–104 %).

## R1.1a Most of the variance is channel, not person

The ratio above compares a within-recording SD computed across three channels with a between-recording SD that itself contains both between-woman and between-visit variance. The defensible statement is a nested decomposition. The design is balanced — 22 women × 2 visits × 3 channels — so the classical nested analysis-of-variance (ANOVA) estimators have closed form; negative component estimates are set to zero, a boundary adjustment. With one prediction per channel, visit and woman, the channel component also absorbs woman-by-channel and visit-by-channel effects and residual variability; the fixed per-lead offset is separated by centring below.

**Table 1b. Variance components of the predicted score (0–40 scale). FELICITy 2, 22 women × 2 visits × 3 channels; unit = woman (nested visits and channels); readout fitted on FELICITy 1, n 144; target PSS-10. Columns as in Table 1. Brackets: 95 % woman-cluster bootstrap CI (2000 resamples).**

| Component | **primary: variance (SD), share** | secondary, preprocessed as FELICITy 1 |
| --- | --- | --- |
| Between women | **1.67 (1.29), 4.2 %** | 4.35 (2.09), 7.2 % |
| Between visits, within woman | **0.00 (0.00), 0.0 %** | 0.00 (0.00), 0.0 % |
| **Between channels, within visit** | **38.08 (6.17), 95.8 % [85.9, 100.0]** | 56.37 (7.51), 92.8 % [81.9, 100.0] |
| Total | **39.75 (6.30)** | 60.72 (7.79) |
| ICC(woman) | **0.042 [0.000, 0.133]** | 0.072 [0.000, 0.153] |

**ICC(woman) = 0.042.** Only about one twenty-fifth of the variance in this readout is a property of the person; nearly all of it is which electrode pair you happened to analyse. Under the mis-specified filter of §M3b the channel component is larger (55.73) but so is the between-woman component (9.09), giving a channel share of 83.9 % and ICC 0.137: the filter changes how much of the readout is attributed to stable between-woman differences, not whether the channel dominates. Preprocessing the test recordings exactly as the training data gives a channel share of 92.8 % and ICC 0.072, within the pre-registered 10-point margin of the primary (§M3b), so the result is not an artefact of a train–test preprocessing mismatch. The between-visit component is estimated at zero, consistent with the high test–retest in §R1.2: the score is reproducible for a given woman *at a given electrode* across fifteen weeks of gestation, while varying between electrodes at one instant by more than it varies between women.

**Post hoc: much of the channel component is a fixed lead offset.** Not pre-registered; identified from Figure 1A. Averaged over recordings, the corrected-filter readout is 23.5 on channel 2, 18.6 on channel 1 and 13.3 on channel 3. The ordering channel 2 > 1 > 3 holds in 80 % of recordings. Subtracting each channel’s cohort mean removes 67 % of the mean within-recording variance (73 % in the secondary arm). The disagreement is therefore largely systematic, a lead-geometry-dependent offset that a per-lead calibration could remove, rather than random noise. Removing the offset does not make the readout a measurement of the woman (post hoc, §M3d). After centring each channel on its cohort mean, the channel share of variance falls from 95.8 % to 68.3 %, but the freed variance goes mostly to the visit: ICC(woman) is 0.092 [0.000, 0.318] and ICC(woman + visit) 0.317.

With channel means estimated without the woman in question, ICC(woman) is 0.115 [0.000, 0.360]; a restricted-maximum-likelihood (REML) mixed model with channel as a fixed effect gives 0.091 [0.000, 0.312]. In the secondary arm, centred ICC(woman) is 0.148–0.176. A per-lead calibration would remove the systematic offset, but not make the readout a property of the woman.

This supersedes the ratio in Table 1 as the paper’s summary statistic. It is both stricter and more damaging: the ratio compares two standard deviations of different things, whereas 4.2 % is the estimated share attributable to stable between-woman differences under this nested model. Like Table 1, the decomposition describes one checkpoint: 96 % is the channel component of this encoder’s readout, not an estimate for frozen encoders in general (§R1.5).

## R1.1b The instability propagates to inference

Channel selection is normally a preprocessing detail, resolved by a quality criterion. The companion paper examines what this does to a pre-registered external test (readout fitted on FELICITy 1, n 144). With the bespoke quality estimator the primary endpoint gave $r = -0.027$ (one-sided $p = 0.536$) and the maternal-ECG secondary $r = +0.190$ ($p = 0.058$); with the corrected omnibus estimator, $p = 0.409$ and $p = 0.079$. Neither endpoint is significant under either estimator. Here we treat the same sweep as a measurement property. We removed the choice and repeated the identical external test under **every** channel criterion, which requires no quality estimator at all.

**Table 2. The same external test under every channel criterion. Hypothesis, model, labels and endpoints fixed; only the channel changes. FELICITy 2, 44 recordings / 22 women (first visit: 22 recordings); unit = recording, permutation over women; readout fitted on FELICITy 1, n 144; target PSS-10; Pearson $r$. Each cell:** primary** / secondary arm preprocessed as FELICITy 1.**

| Channel criterion | Target nearest in time, all 44 | first visit | Target at original timepoint, all 44 | first visit |
| --- | --- | --- | --- | --- |
| quality-selected (as pre-registered) | **+0.067** / +0.111 | **−0.095** / −0.091 | **+0.063** / +0.080 | **+0.137** / +0.087 |
| channel 1 always | **+0.241** / +0.260 | **−0.030** / −0.012 | **+0.290** / +0.270 | **+0.109** / +0.049 |
| channel 2 always | **+0.182** / +0.210 | **−0.047** / −0.093 | **+0.184** / +0.199 | **+0.208** / +0.166 |
| channel 3 always | **+0.136** / +0.137 | **−0.072** / −0.131 | **+0.202** / +0.183 | **+0.010** / −0.032 |
| mean of three channels | **+0.256** / +0.255 | **−0.073** / −0.099 | **+0.307** / +0.272 | **+0.151** / +0.070 |

The estimate ranges from **−0.095 to +0.307** on nothing but the channel criterion and label variant. Its largest value comes from the mean of three channels, and the range spans from no association to one that a single-arm report could present as positive.

Calibrating the largest of these 20 values against the distribution of the maximum under 10,000 block permutations of the labels over women (seed and permutation scheme unchanged):

| Quantity | **primary** | secondary, preprocessed as FELICITy 1 |
| --- | --- | --- |
| Observed maximum | **$r$ = +0.307** (mean of channels, original timepoint, all 44) | $r$ = +0.272 (mean of channels, original timepoint, all 44) |
| Null distribution of the maximum: median, 95th percentile | **+0.333, +0.544** | +0.327, +0.529 |
| **Max-statistic $p$** (search-adjusted) | **0.583** | 0.678 |
| Per-test one-sided $p$ of the maximum (raw) | **0.0112** | 0.0334 |

A search of this size over 22 women returns $r \approx 0.33$ as a matter of routine (null median of the maximum). **No arm in the sweep is significant** in any preprocessing arm, including the quality-selected one once its selection context is acknowledged. Reporting the single largest coefficient with a per-test $p$-value would have yielded one-sided $p = 0.0112$.

## R1.2 The readout is reproducible; no learned stress content was detected

FELICITy 2, 22 women with two visits; unit = woman; Pearson $r$ between visits. Readout fitted on FELICITy 1, n 144. Primary / secondary arm preprocessed as FELICITy 1.

| Quantity | Test–retest across the two visits |
| --- | --- |
| Frozen predictor’s output (quality-selected channel) | **+0.748** / +0.698 |
| Frozen predictor’s output (channel 2) | +0.702 / +0.686 |
| The target instrument it predicts | **+0.179** |

The ECG-derived score is roughly **four times more reproducible than the instrument it is asked to predict**. Taken with Table 1 this is not a contradiction: the readout is a stable measurement of *something* across fifteen weeks of gestation, while being unstable across electrode pairs within one recording and only weakly related to the questionnaire. Whatever it measures is channel-dependent and is not the target.

**Reproducibility of the readout does not imply learned stress content.** We tested this directly, in a pre-registered analysis, on a stress state whose label *is* reliable: laboratory-induced acute stress in WESAD (§R7). There, frozen encoders with a linear readout classify stress above a label-permutation null, but no trained encoder exceeds randomly initialised copies of its own architecture, and the untrained DeepECG-SSL architecture scores higher, though not significantly, than the trained one (mean per-subject balanced accuracy 0.784 against 0.744). There, architecture-matched random features supported acute-stress classification and pretraining added no detectable benefit; the confidence intervals do not exclude benefits or costs of meaningful size. With 15 subjects this excludes neither a pretraining benefit nor a cost of about five points (Hodges–Lehmann CIs of trained minus untrained, descriptive: SimCLR +0.014 [−0.041, +0.053], ECGFounder +0.003 [−0.048, +0.070], DeepECG-SSL −0.034 [−0.116, +0.060]; computed post hoc from the per-subject values). The test–retest contrast above therefore shows that the readout is more consistent across visits than the questionnaire; it does not show that the readout would carry learned stress information if the target were reliable. WESAD has one lead, a different population and a freshly fitted readout, so §R7 does not test the FELICITy readout itself.

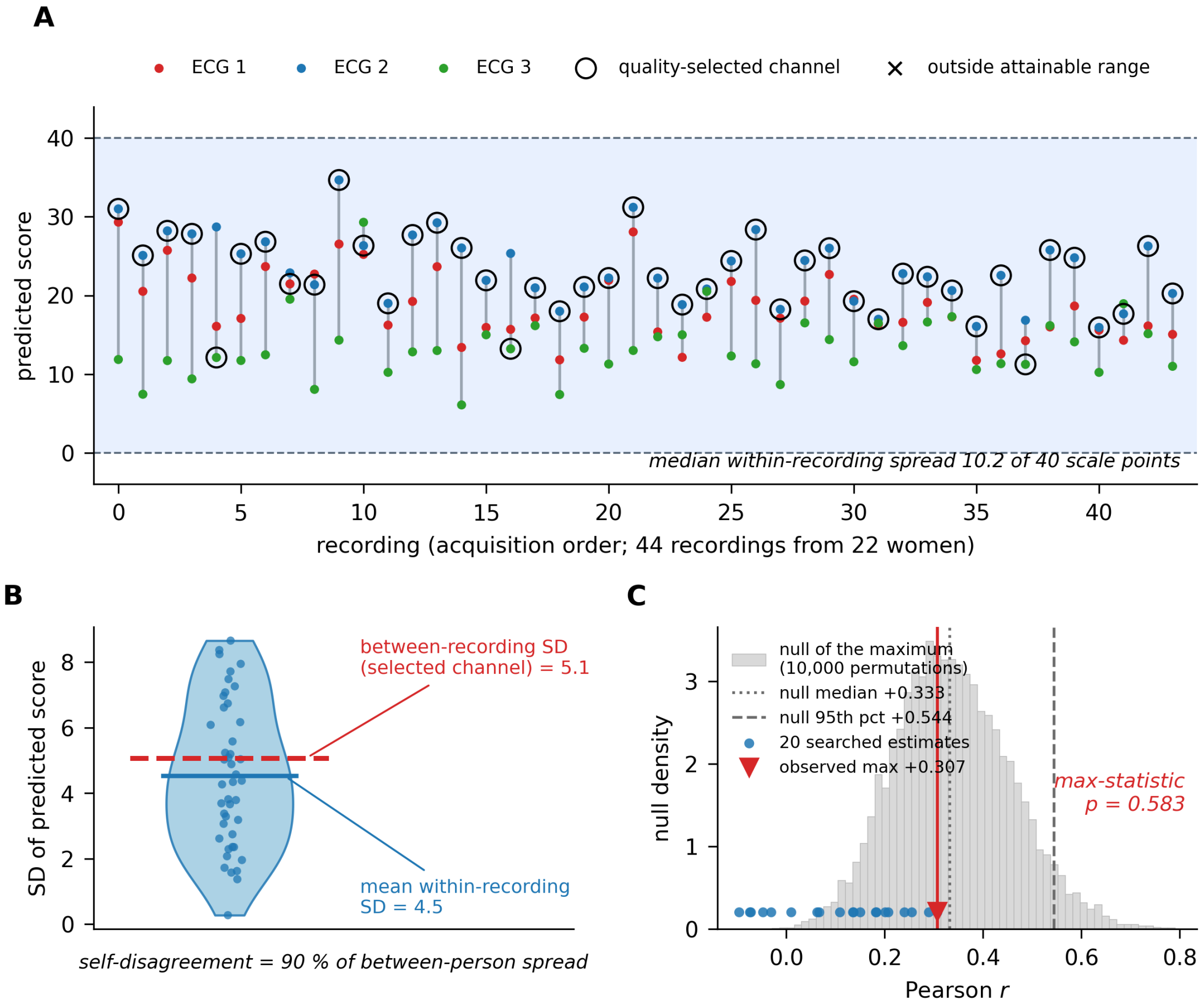

**Figure 1. A frozen ECG encoder disagrees with itself within a single recording.** FELICITy 2, 44 recordings from 22 women; readout fitted on FELICITy 1, n 144; target PSS-10; primary arm of the pre-registered protocol. **(A)** Predicted score for all 44 recordings, in **acquisition order** — deliberately not sorted by the plotted quantity, which would manufacture apparent structure. Each vertical line joins the three simultaneously recorded ECG channels of one recording; coloured dots are channels, black circles mark the channel a signal-quality criterion selected, and crosses would mark values outside the attainable 0–40 range (shaded; none occurred). The height of a typical vertical line is the quantity at issue: median within-recording spread 10.2 of 40 scale points. Channel 2 usually sits highest and channel 3 lowest (post hoc, §R1.1a). **(B)** Within-recording standard deviation across channels (violin, individual recordings overlaid; mean 4.5) against the between-recording standard deviation of the selected channel (dashed, 5.1) — the model’s disagreement with itself is 90 % of its entire between-recording spread (all 44 recordings; 96 % on the 43 with three analysable channels, Table 2b). **(C)** Consequence for inference. The 20 correlation estimates obtained by varying only the channel criterion and label variant (blue), against the permutation distribution of the **maximum** over that search (grey, 10,000 block permutations over women). The observed maximum (+0.307, red) lies inside the null’s bulk, whose median is +0.333; max-statistic $p = 0.583$. Reported as a single per-test result the same coefficient would carry one-sided $p = 0.0112$.

All values are read from run outputs by script; none is typed in.

## R1.3 The instability is graded by measure granularity, and conventional HRV is inflated by missed beats

The obvious objection to §R1–R1.1a is that a readout of an unpredictable target is near-noise, and noise differs across channels trivially. The equally obvious objection is that conventional HRV (Task Force, 1996; Shaffer & Ginsberg, 2017) might be just as unstable, which would make this a statement about electrodes rather than representations. We tested both on the same 43 recordings with all three channels measured, using the five-detector ensemble throughout.

Table 2b was computed under a pre-registered protocol (dated 21 October 2026) that addresses two problems. First, the band-pass filter: a mis-specified design passes about 1.95–156 Hz instead of 0.5–40 Hz (§M3b), and both are reported, the mis-specified one as a sensitivity analysis. Second, an RR-interval (rr) series, the intervals between successive R peaks, taken as every interval in 300–2000 ms. An analysis of beat timing in these recordings found that missed beats, not timing jitter, drive the channel spread of the root mean square of successive differences (RMSSD) and SDNN. As detected under the mis-specified filter, the mean RMSSD is 176.49 ms, against 55.28 ms on beats matched across all three channels. The primary cleaning rule drops any rr longer than 1.5 × the local median, which removes rr intervals that span a missed beat. Successive differences are taken only between adjacent retained rr. Two further rules were pre-specified as secondaries:

- the same rule, also dropping rr shorter than 0.67 × the local median (extra beats);
- the hrv-omnibus package’s own `clean_rr` (20 % beat-to-beat change).

All eight HRV filter × cleaning cells and both readout cells are reported.

**Table 2b. Within-recording SD across three simultaneous channels, expressed against each measure’s own between-recording SD. FELICITy 2, 43 recordings / 22 women; unit = channel within recording; target = the per-channel value of each quantity. The readout rows use heads fitted on FELICITy 1 without the duplicated recordings (perceived stress: n 144; heart rate: 145 participants, as the heart-rate label needs no PSS-10 score). Brackets: 95 % woman-bootstrap CI; parentheses: median across-channel spread. Bold = pre-specified primary cell.** One of the 44 recordings in Table 1 did not yield three analysable channels under the ensemble’s three-vote rule and is excluded here.

| Quantity | mis-specified filter, as detected | correct filter, as detected | **correct filter + gap rule (primary)** | + short-rr rule | `clean_rr` | mis-specified filter + gap / + short / `clean_rr` |
| --- | --- | --- | --- | --- | --- | --- |
| Heart rate, **measured from the signal** | 17 % (3.1 bpm) | 17 % | **8 % [4, 15]** (0.4 bpm) | 7 % | 10 % | 9 % / 8 % / 10 % |

| Quantity | mis-specified filter, as detected | correct filter, as detected | **correct filter + gap rule (primary)** | + short-rr rule | `clean_rr` | mis-specified filter + gap / + short / `clean_rr` |
|---|---|---|---|---|---|---|
| SDNN | 77 % (83.6 ms) | 76 % | **36 % [21, 66]** (15.5 ms) | 33 % | 55 % | 43 % / 42 % / 63 % |
| RMSSD | 88 % (119.1 ms) | 88 % | **64 % [36, 152]** (28.6 ms) | 64 % | 60 % | 67 % / 67 % / 60 % |
| Entropy rate (post hoc†) | — | 47 % | **28 % [18, 48]** (0.32 nats) | — | — | — |
| DFA α1 (post hoc†) | — | 44 % | **45 % [34, 66]** (0.15) | — | — | — |
| Sample entropy (post hoc†) | — | 78 % | **65 % [50, 88]** (0.38) | — | — | — |
| Heart rate, **read out by the encoder** | 40 % (7.5 bpm) | **26 % [20, 39]** (6.0 bpm) | n/a | n/a | n/a | n/a |
| Perceived-stress readout | 76 % (12.4 of 40 pts) | **96 % [79, 129]** (10.6 of 40 pts) | n/a | n/a | n/a | n/a |

Cleaning does not enter a readout; “n/a” marks cells that do not exist. † Nonlinear rows (ER, entropy rate; DFA α1, short-term detrended fluctuation analysis exponent; SampEn, sample entropy): post hoc (§M3c), 42 recordings / 22 women (one recording lacks the 100 rr the indices need), computed only with the correct filter; “—” marks cells not computed. Each readout row’s primary cell is the correct filter. The fraction of rr removed per channel under the primary rule is 2.0 % at the median and 10.0 % at the 90th percentile. Under the correct filter, mean RMSSD over channels falls from 175.48 ms as detected to 80.80 ms under the primary rule, 63.56 ms with the short-rr rule and 47.13 ms under `clean_rr`, which brackets the triple-matched 55.28 ms.

Several conclusions follow. They are separable because the table holds measured and read-out heart rate side by side.

**The acquisition is sound.** Once missed beats are removed, the three electrode pairs agree on heart rate to a median of 0.4 bpm (8 % of between-recording SD; 17 % and 3.1 bpm as detected). They are recording the same heart, so nothing below is attributable to one channel capturing different physiology.

**Much of the instability of conventional HRV is beat-detection error.** The filter specification alone barely moves the HRV rows (SDNN 77 → 76 %, RMSSD 88 → 88 %). Removing rr intervals that span missed beats halves SDNN’s ratio, to 36 % [21, 66] (primary minus the uncleaned, mis-specified-filter cell −0.41 [−0.61, −0.28]). RMSSD falls to 64 %, but its CI is wide, [36, 152], and the corresponding difference, −0.24 [−0.43, +0.39], includes zero. Every cleaning rule leaves RMSSD at 60–67 % and SDNN at 33–63 %. The grading by granularity holds (heart rate < SDNN < RMSSD). Conventional HRV is “in the same range” as the learned readout only for uncleaned beat series. After cleaning, SDNN’s CI lies entirely below the perceived-stress readout’s, and RMSSD’s overlaps it. A channel-stability claim about any HRV index is therefore uninterpretable unless the rr-cleaning rule is stated, just as the detector must be (§M3b).

**A learned readout adds instability of its own.** The encoder reads heart rate well (participant-level 5-fold cross-validated $r = +0.730$, $R^2 = 0.533$). Yet its heart-rate *output* disagrees across channels at 26 % [20, 39] of between-recording SD with the correct filter (40 % under the mis-specified one), against 8 % for heart rate measured directly from the same cleaned beats. Passing a stable quantity through a high-dimensional frozen representation costs stability. The size of the gap is this checkpoint’s. The direction, however, holds across seeds and recipes. In all 30 trained encoders of §R1.5, the window-level cross-channel SD of predicted heart rate (2.12–5.05 bpm) exceeds the cross-channel disagreement of the heart-rate label itself (median absolute difference 0.34 bpm, 90th percentile 1.77 bpm, on the same windows). The two statistics differ, so only the direction is claimed.

**Fitted on the same device, a readout with real signal is channel-stable (post hoc).** The readouts above were fitted on a different recorder and sampling rate, with the same electrode geometry (FELICITy 1). Fitting the heads instead on the Faros channels themselves, leaving one woman out at a time (§M3d), a heart-rate readout is accurate (out-of-sample r +0.973 to +0.991 across four head variants) and channel-stable (within ÷ between 9–12 %, against 26 % for the cross-cohort heart-rate readout above). Part of that readout’s instability is therefore the shift between cohorts and devices. A perceived-stress readout fitted the same way carries no out-of-sample signal (r −0.210 to −0.671); its stability statistics are not interpretable, because its predictions shrink towards the other women’s mean. Gestational age, a reliable target that changes between visits, gives weak signal (r +0.231 to +0.473) and intermediate stability (37–59 %). Channel instability therefore tracks how much real signal a readout fits.

**The perceived-stress readout is the least stable quantity under the correct filter.** Its ratio is 96 % [79, 129], against 76 % under the mis-specified filter (difference +0.20 [+0.04, +0.40]). This is not because its channel disagreement is larger. The within-recording SD is 4.59 points against 5.41, but the between-recording SD is lower still, 4.81 against 7.12, and the mean prediction is 18.57 against 11.20. The readout is therefore sensitive to a pre-processing step that should be irrelevant to it. Seed variation still forbids ranking it against any one HRV index: one recipe re-run under nine seeds spans 44–80 % on this ratio (§R1.5). That the filter specification moves this one checkpoint’s ratio by 20 points is a further reason not to.

**Nonlinear indices fall in the same range (post hoc).** Three time-domain quantities are a narrow comparator for a cohort whose HRV has been analysed with complexity measures, sample entropy and entropy rate among 94 metrics (Mayer et al., 2025). After Table 2b had been seen, we therefore added three nonlinear indices on the same peaks and cleaning (§M3c). Under the primary cleaning rule, their within ÷ between ratios are 28 % [18, 48] for the entropy rate, 45 % [34, 66] for DFA α1 and 65 % [50, 88] for sample entropy (42 recordings / 22 women; median across-channel spread 0.32 nats, 0.15 and 0.38). On the same 42 recordings, heart rate is at 7 %, SDNN at 34 % and RMSSD at 58 %. Each nonlinear point estimate lies below the perceived-stress readout’s 96 % (43 recordings), although the CI of sample entropy overlaps the readout’s. Removing rr that span missed beats lowers the entropy rate (47 → 28 %) and sample entropy (78 → 65 %), but not DFA α1 (44 → 45 %). The nonlinear indices therefore do not change the picture: measured beat-derived quantities are, at the point estimate, more channel-stable than the learned perceived-stress readout, and how stable they are depends on how beats are cleaned. One recording of Table 2b is excluded here: one of its channels yields 70 beats in 40.6 min, a small QRS complex against movement bursts, below the 100 intervals the indices require.

## R1.4 No quality measure was associated with the instability

A natural remedy is to gate on signal quality (Li et al., 2008; Clifford et al., 2012). It does not work here. Beat extraction was quantified three ways, because the usual ratio — beats retained after cleaning ÷ beats detected — presumes the detector found every beat and so cannot see dropout:

**Table 2c. Beat-extraction completeness (1.0 = every expected beat found).**

| Measure | median | 10th percentile | median across-channel range |
| --- | --- | --- | --- |
| Retention (retained ÷ detected) | 0.998 | 0.961 | 0.007 |
| Completeness vs the channel’s own rate | 0.981 | 0.776 | 0.045 |
| Completeness vs expected heart rate given gestational age | 0.946 | 0.702 | 0.056 |

Extraction is near-complete in the median recording, with a tail in which 22–30 % of expected beats are missing. Yet none of these, nor signal quality, predicts how much the readout disagrees across channels (Spearman on the per-recording minimum: retention $\rho = +0.09$, $p = 0.57$; dropout $\rho = +0.11$, $p = 0.48$; completeness vs expectation $\rho = -0.17$, $p = 0.26$; mean signal-quality index (SQI) $\rho = -0.28$, $p = 0.073$).

**None of the four quality measures above, the measures usually proposed for this purpose, showed a statistically significant association with channel spread in this sample; this does not identify a validated gating strategy, which could rest on a threshold or nonlinear relation not captured by these correlations.**

## R1.5 Can training make a readout channel-stable? An energy-regularised (minAction) encoder

§R1.4 found no quality measure associated with the spread. The remaining candidate is in the training objective. An energy term motivated by a minimum-action principle (minAction; Frasch, 2026), which penalises activation magnitude and weight density, may change how many directions a representation uses (§R3a), so it is a plausible route to a readout that depends less on which electrode pair is analysed. We tested this in a pre-registered experiment (§M11): a contrastive one-dimensional residual network (1-D ResNet) trained on all FELICITy 1 maternal segments with and without the energy term, paired by seed; a ridge readout of PSS-10 fitted on FELICITy 1 only; and the §R1 endpoint computed on all three channels of every FELICITy 2 recording. Because the PSS-10 readout carries no signal in any run ($|\rho| \leq 0.12$ across 29 runs, none nominally $p < 0.05$), a second readout was added before it was computed: maternal heart rate, which every encoder must be able to

carry and whose true value is identical across the three channels of one window, so any cross-channel spread in predicted heart rate is error.

*Analysis set.* The 29 encoders were trained without the three duplicate-recording pairs, every readout was fitted on the 144 analysed participants, and FELICITy 2 was segmented with the correctly specified band-pass, as specified in a protocol registered before any output existed (§M11). The design and its decision rules were fixed on a preliminary run of the same 29-encoder design on the 150-ID set, which still contained the duplicated recordings; hypotheses and measures generated by that preliminary run are identified as such.

**Table 2d. Energy-regularised (E) versus plain (P) contrastive encoder, paired by training seed. Encoders trained on FELICITy 1 maternal ECG without the duplicates (41,552 segments, 145 IDs: the 144 analysed participants plus one without PSS-10, which self-supervised (SSL) training never needed); readouts fitted on the 144 analysed participants. Channel and transfer endpoints on FELICITy 2 with the correct filter (44 recordings / 22 women × 3 channels; 17,842 time-aligned 10-s windows for heart rate). Targets: PSS-10 (rows 1–5) and maternal heart rate in bpm (rows 6–7). Analysis unit: recording for endpoints, averaged over recordings; FELICITy 1 segment-level features for structural rows (10,000-segment subsample, 1,088 units); comparison unit: seed pair. λ is the energy term’s share of the contrastive loss at initialisation. Q_full is threshold-free Louvain modularity on the complete unit–unit correlation graph. Exact two-sided Wilcoxon signed-rank.**

| Endpoint (direction favouring E) | λ (pairs) | P mean | E mean | E better in | $p$ |
| --- | --- | --- | --- | --- | --- |
| Within-recording SD, PSS-10 readout (↓) | 10 % (5) | 4.492 | 4.566 | 2/5 | 0.8125 |
| Within-recording SD, PSS-10 readout (↓) | 0.3 / 1 / 3 % (3 each) | 4.412 | 3.397 / 5.176 / 6.335 | 2/3, 2/3, 0/3 | floor 0.25 |
| **Within-recording SD, PSS-10 readout (↓) — confirmatory primary** | **1 %, seeds 3–8 (6)** | **4.589** | **4.893** | **3/6** | **0.84** |
| Within ÷ between ratio, PSS-10 (↓) — initial primary endpoint, replaced after the grid and ladder results were seen | 10 % (5) | 0.632 | 0.683 | 2/5 | 0.8125 |
| … same | 1 %, seeds 3–8 (6) | 0.580 | 0.610 | 3/6 | 0.6875 |
| Heart-rate transfer error, mean absolute error (MAE) in bpm (↓) | 1 % (9) | 6.32 | 6.97 | 3/9 | 0.43 |
| Heart-rate cross-channel SD, bpm (↓) | 1 % (9) | 2.75 | 3.09 | 3/9 | 0.13 |
| Units per principal component (↓, more localised); pre-specified | 1 % (9) / 3 % (3) / 10 % (5) / 0.3 % (3) | — | — | 9/9, 3/3, 5/5, 2/3 | 0.0039, 0.25, 0.0625, 0.5 |

| Endpoint (direction favouring E) | λ (pairs) | P mean | E mean | E better in | $p$ |
| --- | --- | --- | --- | --- | --- |
| Newman $Q$, top 5 % edges (↑) — declared, failed qualification | 10 % (5) / 1 % (9) | 0.415 / 0.425 | 0.511 / 0.341 | 5/5, 2/9 | 0.0625, 0.13 |
| Threshold-free modularity $Q_{\text{full}}$ (↑) — measure selected post hoc on the preliminary run (§M11); does not meet its qualification rule in the analysed run (see text) | 1 % (9) | 0.135 | 0.245 | **9/9** | **0.0039** |
| Threshold-free modularity $Q_{\text{full}}$ (↑) — as above | 0.3 % (3) / 3 % (3) / 10 % (5) | — | — | 2/3, 3/3, 5/5; 19/20 over all λ | 0.5, 0.25, 0.0625 |

Context, same pipeline: plain-arm within-recording SD over nine seeds **3.4–5.6**, ratio 44–80 %; untrained encoder of the same architecture (3 seeds) heart-rate transfer error 7.4 bpm and cross-channel SD 5.1 bpm; production SimCLR (readouts fitted at n 144) transfer error 6.13, cross-channel SD 2.83, and on the PSS-10 channel endpoint within 2.84, between 4.45, ratio 64 %; column-shuffle null for $Q_{\text{full}}$ 0.018–0.020.

**Channel stability: not confirmed.** At no λ did the energy term consistently reduce within-recording SD. One directional hypothesis — energy at $\lambda = 1\ \%$ lowers within-recording SD — was generated in the preliminary run (3/3 ladder seeds) and fixed before six fresh seeds were trained, with a pre-registered rule requiring 6/6. It reached 3/6 ($p = 0.84$) and is not confirmed; in the preliminary run it had reached 4/6 ($p = 0.84$). Here the 1 % ladder rung itself is 2/3, no rung is 3/3, and the original primary, the ratio, favours the energy arm in 2/5 grid pairs: no consistent direction. The p values are exact two-sided Wilcoxon signed-rank tests on the paired differences, so equal p values can arise from different counts.

**Where truth is known, still null.** The heart-rate readout passed its positive control (participant-level out-of-fold $r$ 0.979–0.992 on FELICITy 1 in every trained run), so this readout demonstrably carries its target. The energy term gave no transfer gain (better in 3/9 pairs, $p = 0.43$) and no gain in cross-channel agreement (3/9, $p = 0.13$); neither primary reaches $\alpha = 0.025$ in either direction. The untrained control recovers heart rate in-distribution ($r$ 0.964–0.970) **and also transfers**: transfer error 7.4 bpm, against 5.0–9.0 bpm for every trained run but the worst (`energy0.03_s1`, 11.56 bpm); 11 of 29 trained runs transfer worse than the best untrained seed. Transfer therefore does not require training; under the pre-registered untrained-encoder control transfer error is largely a property of the architecture’s convolutional features. Training still lowers cross-channel disagreement of the predicted heart rate: its cross-channel SD is below the best untrained seed in 28 of 29 trained runs. This closes the stability question more firmly than the PSS-10 readout could, because a null on a readout that carries no signal is uninformative.

**Structure: changed.** The energy term reorganises the representation. On the pre-specified localisation measure, each principal direction is carried by fewer units in all 17 pairs at λ ≥

1 % (2/3 at 0.3 %): 9/9 at 1 % ($p = 0.0039$), 3/3 at 3 % ($p = 0.25$), 5/5 at 10 % ($p = 0.0625$). The modularity measure originally declared — Newman $Q$ on the top 5 % of edges — rose in 5/5 pairs at 10 % but in only 2/9 at 1 % ($p = 0.13$, i.e. toward lower modularity), and failed a qualification rule fixed before its alternatives were computed (§M11). The measure that replaced it, selected post hoc on the preliminary run, is threshold-free Louvain modularity on the complete unit-correlation graph; it rises in 19 of 20 pairs (9/9 at $\lambda$ = 1 %, $p = 0.0039$; null ≈ 0.02). **In the analysed run the measure does not meet the rule that selected it:** its rank correlation with the number of graph components across the 29 runs is +0.55 (+0.27 in the preliminary run), above the 0.5 limit, and no other candidate qualifies either. Under that rule no modularity claim is made; the modularity result is reported only as a direction.

**Reading.** The energy term changes representation structure without a detectable change in channel stability or transfer. Two consequences for this paper. First, the instability of §R1 is not removed by the one training-time remedy we could test. Second, the seed spread qualifies every single-encoder comparison on this endpoint (§R1.6). Scope: one architecture, a contrastive objective, 20-epoch encoders, and training data with no channel variation. Post hoc (§M3d), exact 90 % Hodges–Lehmann intervals bound these nulls. On within-recording SD (six confirmatory pairs) the interval is −1.33 to +2.07 PSS-10 points, so an effect of 1 point is not excluded. On heart rate the energy arm is equivalent to the plain arm within ±1 bpm in cross-channel SD (−0.01 to +0.67 bpm) and, in transfer error, within ±5 bpm, the smallest accuracy tolerance allowed for heart-rate monitors (IEC, 2011), but not within ±1 bpm (−0.31 to +1.75 bpm).

**Functional correlates.** A second pre-registered protocol asked whether the reorganisation changes robustness to the loss of feature units, the heart-rate selectivity of unit communities, or inference energy, using the same 29 encoders (nine pairs at $\lambda$ = 1 %). It found no difference in robustness, a selectivity difference explained by the units’ layer of origin rather than by the community structure, and 1.5 % lower inference energy on a dense graphics processor; these properties are outside the question of this paper and are not interpreted further.

## R1.6 Training seed alone moves the channel endpoint

One recipe re-run under nine training seeds (the plain arm of §R1.5, identical data, architecture and hyperparameters) gives a mean within-recording SD of 3.4 to 5.6 points and a within ÷ between ratio of 44 % to 80 %. That range contains the 4.5 points of the encoder in §R1 and is as large as any difference between training arms or $\lambda$. On this endpoint, therefore, a single checkpoint cannot rank encoders or training recipes; every encoder in §R1–R1.3 is a single checkpoint, as pretrained foundation models usually are. Participation ratio, by contrast, is stable across seeds within one recipe (§R3a).

## R2 Linear projection onto an HRV panel removes a minority of embedding variance

**Table 3. Fraction of each representation’s variance removed by projecting out the pruned HRV panel (effective rank 4–5). FELICITy 1, maternal ECG, n = 144.**

| Representation | Variance removed |
|---|---|
| untrained control | 16.2 % |
| DeepECG-SSL | 15.9 % |
| ECGFounder | 13.5 % |
| SimCLR | 9.9 % |

**Projection onto the pruned HRV panel removes at most about one-sixth of any representation’s variance**, and the untrained control is not meaningfully less HRV-explained than any trained encoder. This bounds what “the embedding beats HRV” can mean: these are not competing descriptions of the same information, and a performance difference between them is not evidence about variability content.

## R3 Representational geometry does not track architecture

**Table 4. Linear centred kernel alignment (CKA) between maternal-ECG representations (Kornblith et al., 2019), before and after HRV removal. FELICITy 1, n = 144. Features are z-scored before CKA.**

| Pair | Full representation | HRV-orthogonal remainder |
|---|---|---|
| ECGFounder ↔ SimCLR | **0.776** | 0.752 |
| DeepECG-SSL ↔ SimCLR | 0.645 | 0.603 |
| ECGFounder ↔ DeepECG-SSL | 0.613 | 0.569 |
| ECGFounder ↔ untrained | 0.544 | 0.486 |
| SimCLR ↔ untrained | 0.496 | 0.447 |
| **DeepECG-SSL ↔ untrained** | **0.320** | 0.296 |

Three observations, reported descriptively. **With three trained encoders that differ simultaneously in architecture, pretraining corpus and objective, no factor is separately identifiable**, and we therefore make no causal attribution; dissociating them would need encoders sharing an architecture across corpora.

A RegNet-style convolutional neural network (CNN) pretrained on 10 million diagnostic ECGs and a ResNet trained contrastively on 150 pregnant women form the **most similar pair in the matrix** (0.776), sharing neither architecture nor corpus — so whatever drives representational similarity here, it is not architectural family. The transformer is **furthest from random** (0.320), and is also the only encoder whose pretraining objective is sequential rather than instance-discriminative.

And the untrained control sits at CKA 0.50–0.54 from two trained encoders — **closer to them than the transformer is to the control (0.320)**. CKA is a normalised similarity index, not a share of variance, so this does not license the statement that half of a trained encoder’s structure is random; what it does show is that a randomly initialised network of the same architecture already occupies a region of representation space measurably close to the trained ones. This also explains why a failed checkpoint load can go unnoticed (§M3).

**Nonlinear similarity gives the same picture (post hoc).** Kernel CKA (§M3c) orders the six encoder pairs exactly as linear CKA does at all three bandwidths, from ECGFounder–SimCLR (0.817, 0.799 and 0.785 at 0.5, 1 and 2 × the median distance) to DeepECG-SSL–untrained (0.482, 0.401 and 0.350). Rank representational similarity analysis (RSA) keeps the same most and least similar pairs (0.629 and 0.381) and swaps two pairs in the middle. HRV removal lowers linear CKA for every pair, and kernel CKA at the two wider bandwidths for every pair. At the narrowest bandwidth and under RSA, the most similar pairs stay level or rise slightly (ECGFounder–SimCLR 0.817 → 0.825; RSA 0.629 → 0.633), while every pair involving the untrained control falls in kernel CKA. The overlap between encoders is therefore not an artefact of linear CKA. The part of it that HRV removal takes away is consistent with global, high-variance structure rather than local neighbourhoods.

Removing HRV lowers every pair by 0.02–0.06, consistent with §R2: most of the measured similarity between these encoders remains after this projection.

## R3a How many directions does each representation actually use?

Pairwise similarity asks whether two representations are alike. It cannot say how much structure either one has. We therefore audited each encoder’s own eigenspectrum at participant level ($n = 144$), reporting the share carried by the first principal component (PC1), the number of components reaching 90 % of variance, and the participation ratio (PR), $(\Sigma\lambda)^2/\Sigma\lambda^2$ — a threshold-free effective dimensionality. Each is compared against a **column-shuffle null** that destroys all between-feature covariance while preserving every marginal, so any concentration that survives is structure rather than a finite-sample artefact of $p \gg n$.

**Table 4a. Effective dimensionality of each representation. Untrained is the mean over five seeds. FELICITy 1, maternal ECG, n = 144, participant-mean embeddings.**

| Representation | dim | PC1 share | Components for 90 % | Participation ratio | Shuffle null (PC1 / PR) |
| --- | --- | --- | --- | --- | --- |
| **Untrained control** | 768 | **73.5 %** | **2.8** | **1.8** | 2.0 % / 103.8 |
| ECGFounder | 1024 | 40.6 % | 19 | 5.2 | 4.9 % / 58.2 |
| DeepECG-SSL | 768 | 19.9 % | 17 | 10.0 | 3.5 % / 58.9 |
| SimCLR | 1088 | **8.9 %** | **51** | **34.0** | 1.9 % / 108.9 |

Every observed spectrum is far more concentrated than its shuffle null (PC1 of 9–74 % against 2–5 %), so all four representations carry real covariance structure at this sample size.

**The ordering is the finding, and it runs opposite to intuition.** The **untrained network is by far the most concentrated**: 73.5 % of its variance lies on a single direction and its participation ratio is **1.8**, i.e. it behaves almost as a one-dimensional projection. Training *diversifies*: participation ratio rises to 5.2 (ECGFounder), 10.0 (DeepECG-SSL) and 34.0 (SimCLR). Concentration across seeds is tight (PC1 SD 0.022, PR SD 0.08), so this is a property of the untrained architecture, not a draw.

Two consequences.

**A high PC1 share is not evidence of learned structure — it is closer to evidence of the absence of it.** Reports that a foundation model’s first component carries a large share of variance, offered as a sign that the embedding is “highly structured”, should be read against an untrained control of the same architecture; here that control is *more* concentrated than any trained encoder.

**Dimensionality and similarity are genuinely independent axes.** §R3b finds the untrained control sits at CKA 0.26–0.58 from the trained encoders (Table 4c) — moderately close. §R3a finds it uses a twentieth of SimCLR’s effective dimensions. A representation can be geometrically adjacent to another and still carry far less structure, so a similarity scalar alone will not reveal what an encoder has learned. We would recommend reporting effective dimensionality alongside any similarity analysis, with an untrained control for both.

**Each row of Table 4a is one checkpoint.** Unlike the channel endpoint, participation ratio is stable across seeds within one recipe — the 20-epoch contrastive ResNet of §R1.5 gives 9.0–10.2 over nine seeds in its plain arm (3.4–14.3 with the energy term) — but it is strongly recipe-dependent: the production SimCLR checkpoint of the same architecture, trained with a different recipe, gives 34.0 on the identical computation. ECGFounder’s 5.2 (~10 M ECGs) against SimCLR’s 34.0 (150 participants) might be read as showing that more pretraining data does not buy more diverse representations. That comparison does not isolate corpus size: within one architecture, a change of recipe ($\tau$ 0.5→0.1, batch 64→128, 200→20 epochs, and a quality-filtered ~6,030-segment training set — 6,062 before NaN removal — versus all 43,164 FELICITy 1 segments) moves this quantity more than three-fold, so the ordering in Table 4a compares recipes as much as corpora or encoders. The robust statement is the one above — every trained encoder is far less concentrated than the untrained control.

## R3b The untrained control is a distribution, not a point — and CKA alone would have misled us

Every comparison against “the untrained control” above rests on one random initialisation. We repeated the initialisation five times (seeds 1–5, identical architecture and extraction) to put an interval on it, and computed representational similarity three ways rather than one.

**Table 4b. Five random initialisations: predictive performance is seed-unstable, geometry is not. FELICITy 1, maternal ECG, n = 144, participant level.**

| Quantity | Across 5 seeds |
| --- | --- |
| AUC on PSS-10 ≥ 19, participant level | 0.525, 0.530, 0.553, 0.587, 0.589 — **mean 0.557, SD 0.030** |

**This is a material qualification of §R4.** The observed seed range itself (0.525–0.589) **contains DeepECG-SSL (0.573)**, and a ±2 SD interval on the untrained control, roughly [0.496, 0.618], also contains the best trained arm in the study (ECGFounder, 0.604); all at n 144. Had we drawn seed 5 (0.525), DeepECG-SSL would sit above the control; seed 3 (0.589) puts the control above it. **Any single-seed trained-versus-untrained comparison in this literature, including an earlier one by the present authors, is reporting one draw from a distribution about 0.06 AUC wide.** The control is also unstable to cohort composition: with the same five seeds, removing the six participants with duplicated recordings (n 150 →

144) moved the seed mean from 0.522 to 0.557, about as much as the seed-to-seed SD (0.026 at n 150, 0.030 at n 144), so untrained-control AUCs at this sample size should not be read to the second decimal.

## Three similarity measures, because CKA alone is not sufficient

Linear CKA is the field default, but it is contested: it is dominated by a few high-variance directions and can be insensitive to differences that matter functionally, and orthogonal Procrustes — a true metric — is often recommended in its place (Williams et al., 2021). We therefore report CKA alongside **normalised orthogonal Procrustes similarity** and **mutual 10-nearest-neighbour (kNN) overlap**, which probes purely local structure.

**Table 4c. Similarity of the untrained control to each trained arm (mean ± SD over 5 seeds). FELICITy 1, maternal ECG, n = 144. Features are centred but not z-scored, which is why seed-1 values differ from Table 4.**

| | CKA | Procrustes | kNN overlap |
| --- | --- | --- | --- |
| ECGFounder | 0.577 ± 0.015 | 0.208 ± 0.011 | 0.306 ± 0.009 |
| SimCLR | 0.402 ± 0.008 | −0.029 ± 0.007 | 0.262 ± 0.006 |
| DeepECG-SSL | 0.264 ± 0.003 | −0.014 ± 0.009 | 0.203 ± 0.007 |

**Table 4d. Two untrained seeds compared with each other (10 pairs) — the measures disagree sharply. FELICITy 1, maternal ECG, n = 144.**

| Measure | Mean | Range |
| --- | --- | --- |
| CKA | **0.995** | 0.991–0.997 |
| Procrustes | 0.894 | 0.875–0.910 |
| kNN overlap | 0.867 | 0.848–0.885 |

These similarity measures use no labels, but they depend on which participants are included; Tables 4c–4d moved by at most 0.009 between n 151 and n 144.

Two conclusions, one substantive and one methodological.

**Substantively:** similarity to the trained encoders is highly stable across seeds on every measure (SD ≤ 0.015), so statements of the form “a random network of this architecture sits this far from the trained ones” are properties of the architecture, not accidents of a draw. Under all three measures ECGFounder is nearest to random and the two self-supervised encoders furthest, though their *order* swaps between measures and both sit at the floor under Procrustes — so “DeepECG-SSL is furthest from random” should not be stated as a fact about the encoders when it is partly a fact about the metric.

**Methodologically:** CKA puts two independently initialised random networks at **0.995**, while Procrustes and kNN put them at 0.89 and 0.87 (Table 4d). CKA compresses differences near the top of its range exactly where the interesting comparisons live. Had we used CKA alone we would have concluded that random initialisation is essentially irrelevant to representational geometry; the other two measures separate random from trained geometry more clearly. **A representation audit should not rest on a single similarity measure**, and we would encourage reporting at least one metric-space measure alongside CKA.

## R4 Incremental performance differences depend on signal source

**Table 5. AUC added over a pruned HRV panel, identical folds, binary target (PSS-10 ≥ 19). FELICITy 1, n = 144 (participant without a PSS-10 score excluded); participant level.**

| Encoder | Mean across signal sources | Maternal ECG | Abdominal ECG |
| --- | --- | --- | --- |
| DeepECG-SSL | +0.038 | **+0.099** | +0.045 |
| SimCLR | −0.031 | **+0.068** | **−0.176** |
| untrained control | −0.030 (maternal only; **single seed**; see §R3b — the control’s AUC spans 0.525–0.589 across five) | −0.030 | — |

On maternal ECG both trained encoders add more than the untrained control (+0.099 and +0.068 against −0.030). Aggregated across signal sources the trained mean is +0.004, above the untrained control’s −0.030, but that control was run on maternal ECG only, so the comparison is not like-for-like; the trained mean is itself close to zero, and SimCLR is strongly negative on abdominal ECG.

The defensible statement is narrow: *on the maternal ECG both trained encoders showed higher observed AUC than an HRV panel alone (descriptive differences, without uncertainty estimates), and this does not generalise across signal sources.* The untrained comparator contributes a single row for this target, from a single seed, while five seeds span AUC 0.525–0.589 (§R3b), which limits the contrast in both directions.

## R5 The HRV-adversarial orthogonal subspace (HAOS) is a negative result, and informative because of it

Orthogonalising a representation against HRV does not unmask outcome signal.

Under **fold-internal** projection on FELICITy 1 (n 144; cortisol n 109) the trained encoders’ effects *shrank by about a third*: the mean effect ($|r|$, or $2|AUC − 0.5|$ for the binary target; descriptive mean over the four targets) fell from 0.158 to 0.110 on maternal ECG and from 0.125 to 0.085 over all three signal sources. The untrained encoder did not outperform the trained encoders on the HRV-orthogonal remainder: on maternal ECG, the only source on which it was run, its remainder effect (0.084) was below every trained encoder’s (0.087–0.136). A *k*-nearest-neighbour versus ridge diagnostic gave no indication, under the tested conditions, that HRV information is recoverable nonlinearly beyond a linear readout, so the null is unlikely to reflect only a failure of linear removal.

The methodological conclusion is independent of the physiology: **a subtraction-based representation audit must fit its projection inside the training fold**; a full-sample projection lets the test participants shape what is removed. Every finding above uses the fold-internal version.

**A worked example of the leak.** To show what the full-sample shortcut does, we re-ran the same analysis on FELICITy 1 (n 144) with one change: the HRV projection was fitted on all participants, test fold included. This arm is deliberately leaky and is reported as a control, not as a finding. Nothing else differs. The full embedding’s effect is identical in both arms, because only the projection moves. The remainder effect ($|r|$, or $2|AUC − 0.5|$ for the binary target), however, rose for the trained encoders from a mean of 0.085 (fold-internal) to 0.134 (full-sample), and it rose in 26 of the 36 encoder × signal × target rows. For the untrained control, which was run on maternal ECG only, it rose from 0.084 to 0.168 and rose in 4 of 4 rows. The leaky projection therefore doubles the remainder effect in the one representation that learned nothing, and raises it by about half in the trained ones. The inflation is largest where nothing was learned. Under full-sample projection, the untrained control’s 0.168 exceeds every trained encoder’s mean over all three signal sources (0.124–0.141). On maternal ECG, the like-for-like comparison, the trained encoders’ means are 0.152–0.213, so the untrained control still sits below them. A reader given only the pooled leaky numbers could thus conclude that an untrained network carries more HRV-independent signal than trained ones. That conclusion comes from the projection, not from the representations.

## R6 A causal test of what a representation axis responds to

**Table 6. Interval-wise time-warp intervention. DeepECG-SSL, maternal ECG, n = 52 recordings.**

| Quantity | Value |
| --- | --- |
| Identity gate ($k = 1$ warp) | median $r$ = **0.99995** (minimum 0.9995) |
| Round-trip gate (warp → un-warp vs original) | median $r$ = **0.992** (minimum 0.965) |
| Variability-axis dose response to imposed RR variability | slope 2.601, $r = 0.880$ |
| Axis shift under RR warping vs under amplitude scaling | **279-fold** (5.131 vs 0.018) |

The axis moves monotonically with interval-wise temporal resampling and responds about 279 times less to the tested amplitude scaling. This shows a response to the intervention, not a specific sensitivity to RR variability independent of morphology, rate and interpolation. This is a causal attribution — the intervention is applied to the signal and the representation is observed to move — rather than a correlation between an axis and a summary statistic.

The dissociation is **one-sided** and we report it as such: we did not establish that the variability axis is insensitive to manipulations of heart rate, so we can show that it is not an amplitude axis, but not that it is separable from a rate axis.

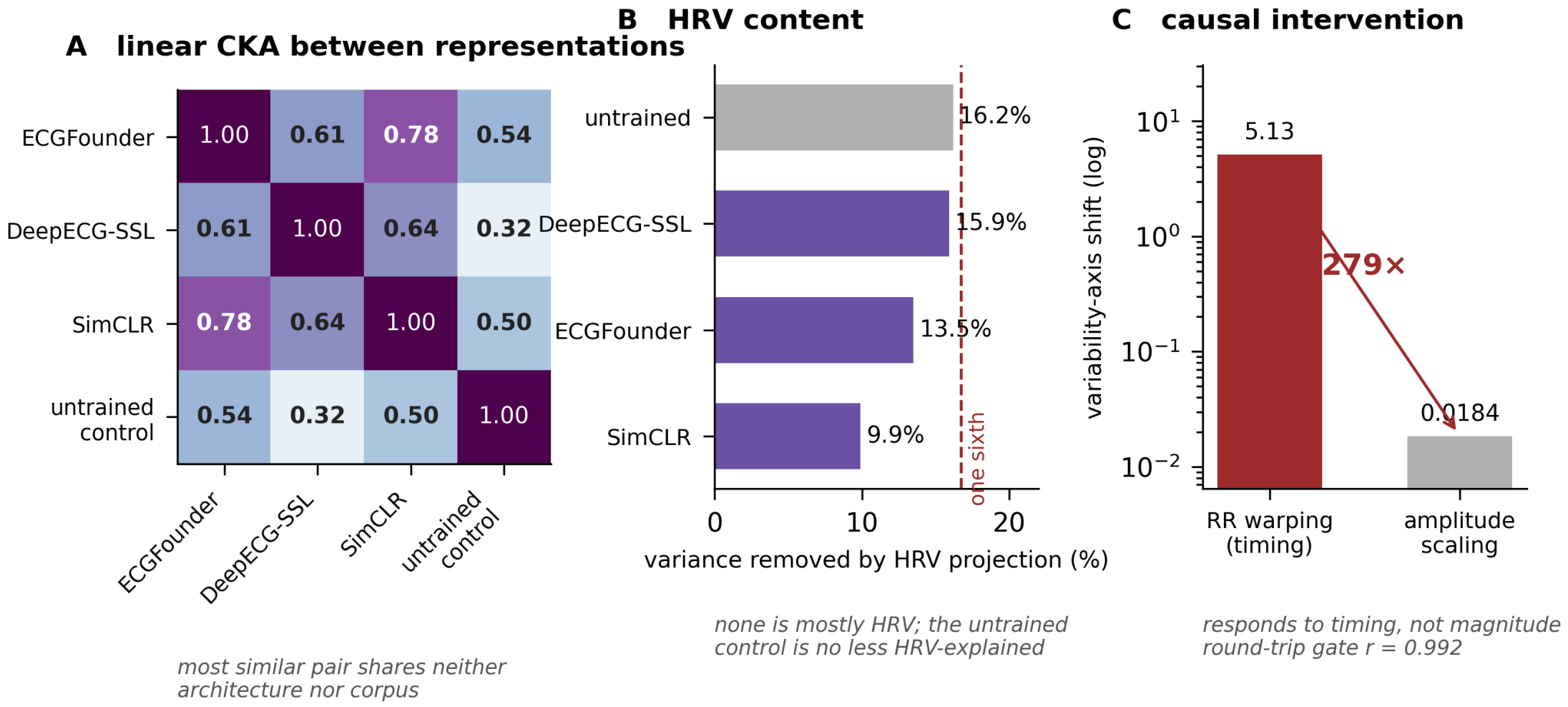

**Figure 2. The representation audit.** **(A)** Linear CKA between the four maternal-ECG representations (FELICITy 1, $n = 144$). The most similar pair — ECGFounder and SimCLR at 0.776 — shares neither architecture nor pretraining corpus, while the transformer sits furthest from the untrained control (0.320). Note that the untrained control sits at 0.50–0.54 from two trained encoders. **(B)** Fraction of each representation’s variance removed by projecting onto the collinearity-pruned HRV panel (effective rank 4–5). None exceeds one sixth, and the untrained control (16.2 %) is no less HRV-explained than the trained encoders. **(C)** Causal intervention: the variability axis shifts 5.13 under interval-wise RR warping against 0.018 under amplitude scaling, with a round-trip fidelity gate of $r = 0.992$. **Caveat:** this ratio compares responses to two different manipulations whose magnitudes are not matched in a common unit, so the figure 279 should be read as indicating a large qualitative dissociation rather than as a calibrated effect size; expressing each intervention per standard deviation of its natural variation in the cohort is the correct normalisation and is outstanding.

## R7 External positive control: acute stress on WESAD

> **This analysis was pre-registered (§M12) before any encoder of this study, trained or randomly initialised, had been applied to WESAD; its one deviation, documented before any readout existed, is described in §M12. The HRV baseline comes from an earlier analysis of the same WESAD windows, whose** **per-subject values the present pipeline reproduced exactly; no other result of that analysis is used.**

§R1.2 contrasts a reproducible readout (test–retest 0.748) with a target of low longitudinal consistency (0.179). If the failure lay only in the target, the same frozen encoders, with the same readout pipeline, should carry a stress state whose label is reliable, and should carry more of it than untrained copies of their own architectures. WESAD provides such a label: laboratory-induced acute stress with protocol-defined labels, 15 subjects, chest ECG. On WESAD a self-supervised ECG network has reported 0.969 three-class accuracy with folds drawn over shuffled windows (Sarkar & Etemad, 2022), so windows of one subject sat on both sides of each split; every analysis here holds out whole subjects. The test is the paper’s readout pipeline unchanged — encoder frozen, linear readout fitted on training subjects only — evaluated leave-one-subject-out. The pre-registered primary comparison is each trained encoder against five randomly initialised copies of its own architecture (H2, Holm over three); the comparison with a conventional HRV baseline is secondary (H1, Holm over three).

**Table 7. Frozen encoders, their untrained copies and an HRV baseline on acute stress. WESAD, 15 subjects (3,265 non-overlapping 10-s windows), chest ECG (one lead); target: stress versus non-stress (baseline + amusement), binary; readout: standardisation + logistic regression, C = 1 (primary readout); analysis unit: subject (leave-one-subject-out, 15 folds; balanced accuracy per held-out subject, then mean over the 15 subjects; chance 0.50). Tests: exact two-sided Wilcoxon signed-rank over subjects.**

| Representation | Mean per-subject balanced accuracy | vs own untrained copies (H2, primary): subjects above; Holm $p$ | vs HRV baseline (H1, secondary): subjects above; Holm $p$ | H1 Hodges–Lehmann difference [exact 95 % CI] |
| --- | --- | --- | --- | --- |
| HRV logistic regression (HR, SDNN, RMSSD)[a] | 0.721 | — | — | — |
| SimCLR | 0.681 | 9/15; 1.000 | 5/15; 0.312 | −0.040 [−0.085, +0.004] |
| ECGFounder | 0.724 | 8/15; 1.000 | 6/15; 1.000 | −0.001 [−0.052, +0.054] |
| DeepECG-SSL (HeartWise) | 0.744 | 7/15; 1.000 | 7/15; 1.000 | +0.013 [−0.044, +0.085] |
| Untrained control (DeepECG-SSL architecture, 5-seed mean)[b] | 0.784 | — | 11/15; 0.073 (raw, descriptive) | — |
| Untrained SimCLR architecture (5-seed mean)[b] | 0.681 | — | 2/15; not tested | — |
| Untrained ECGFounder architecture (5-seed mean)[b] | 0.712 | — | 6/15; not tested | — |

| Representation | Mean per-subject balanced accuracy | vs own untrained copies (H2, primary): subjects above; Holm $p$ | vs HRV baseline (H1, secondary): subjects above; Holm $p$ | H1 Hodges–Lehmann difference [exact 95 % CI] |
| --- | --- | --- | --- | --- |
| HR only (descriptive) | 0.709 | — | 6/15; not tested | — |
| Label-permutation control[c] | 0.499 | — | — | — |

[a] Beats detected with the NeuroKit2 `neurokit` single detector, **not** the five-detector ensemble used elsewhere in this paper (§M3b), so that the baseline stays identical to the earlier study’s; the present pipeline reproduced its 15 per-subject values exactly (maximum $|\Delta| = 0$). The declared secondary HRV row on ensemble peaks scores 0.716 (paired $p$ against SimCLR 0.135, ECGFounder 0.934, DeepECG-SSL 0.525; descriptive); it is never substituted for 0.721. “Subjects above” counts strict exceedance; H1 for SimCLR and ECGFounder has one zero difference each, dropped ($n = 14$); Hodges–Lehmann estimates and CIs use all 15 differences, zeros included. Raw H1 $p$: 0.104, 0.903, 0.720; raw H2 $p$: 0.389, 0.978, 0.489. [b] Seed means, seeds 1–5. DeepECG-SSL architecture: 0.791, 0.777, 0.780, 0.774, 0.800 (SD 0.011). SimCLR: 0.680, 0.680, 0.711, 0.674, 0.660 (SD 0.019). ECGFounder: 0.721, 0.707, 0.708, 0.713, 0.712 (SD 0.005). The pre-registered seed-range condition (trained mean above the highest of its five seed means) is met by ECGFounder only (0.724 against 0.721). [c] Mean of the three trained encoders’ permutation means (100 within-subject label permutations each): SimCLR 0.508 (SD 0.046, 95th percentile 0.580), ECGFounder 0.499 (0.040, 0.568), DeepECG-SSL 0.490 (0.055, 0.575). Seed-1 untrained copies: SimCLR 0.517, ECGFounder 0.514, DeepECG-SSL 0.504. HRV 0.500 (SD 0.0004; degenerate, see text). For every permuted representation (the three trained encoders, the three seed-1 copies and HRV) the observed mean exceeds all 100 of its permutation means (descriptive $p = 0.0099$, the smallest attainable with 100 permutations).

**Outcome under the pre-registered decision table.** Read narrowly, architecture-matched random features supported acute-stress classification, and pretraining provided no detectable incremental benefit in this sample. With 15 subjects this excludes neither a pretraining benefit nor a cost of about five points (Hodges–Lehmann CIs of trained minus untrained, descriptive: SimCLR +0.014 [−0.041, +0.053], ECGFounder +0.003 [−0.048, +0.070], DeepECG-SSL −0.034 [−0.116, +0.060]; computed post hoc from the per-subject values). All three trained encoders classify acute stress above their label-permutation distributions (observed 0.681–0.744 against 95th percentiles of 0.568–0.580), so each “carries stress” in the pre-registered sense. None exceeds randomly initialised copies of its own architecture: every H2 has Holm $p = 1.000$, and only ECGFounder meets the seed-range condition. The set of encoders that carry stress beyond their untrained copies is therefore empty. No encoder differs significantly from HRV in either direction, and none is significantly below its own untrained copies. The nested-C secondary readout gives the same outcome class. Heart rate alone reaches 0.709, but which features the random networks use was not tested.

Four qualifications belong with this result.

- **The untrained DeepECG-SSL architecture scores higher than the trained encoder, not significantly.** Its five-seed mean, 0.784, is the highest value in Table 7; trained DeepECG-SSL (0.744) lies below every one of the five seed means (0.774–0.800). The paired difference is not significant (H2 raw $p = 0.489$; trained above untrained in 7/15 subjects), so this is not the pre-registered finding that “pretraining degraded this signal”. Nor is it evidence that random features beat HRV: that comparison is descriptive, outside both test families, and not significant ($p = 0.073$; 11/15 subjects above).
- **SimCLR’s equality with its untrained copies is a coincidence of averages.** Trained SimCLR (0.68082) and the mean of its five untrained copies (0.68084) agree to four decimals, but their per-subject values do not: the paired differences run from −0.298 to +0.130 (W+ 76, W− 44), and linear CKA between the trained features and those of the seed-1 copy is 0.218. The equal means carry no information beyond the non-significant H2.
- **The comparison with HRV is unresolved, not an equivalence.** No H1 is significant, but the exact 95 % CIs of the Hodges–Lehmann differences are wide: [−0.085, +0.004] for SimCLR, [−0.052, +0.054] for ECGFounder and [−0.044, +0.085] for DeepECG-SSL. The lower bounds for SimCLR and ECGFounder lie below −0.05, so a deficit of more than five points against HRV is not excluded for them; DeepECG-SSL’s lower bound lies just above −0.05. With 15 subjects neither a difference from HRV nor equivalence to it is established. Post hoc (§M3d), exact 90 % Hodges–Lehmann intervals, equivalent to two one-sided tests at $\alpha = 0.05$ (Lakens, 2017), place ECGFounder within ±0.05 of HRV ([−0.043, +0.033]) and SimCLR within ±0.05 of its untrained copies ([−0.015, +0.048]); for the other four comparisons the smallest margin the data exclude is 0.063–0.110, so equivalence within five points is not shown for them.
- **The HRV row’s permutation control is uninformative.** Under within-subject label shuffling, the three-feature HRV readout predicted a single class for every window of the held-out subject in 1,492 of the 1,500 permuted fold fits (99.5 %), so its permuted balanced accuracy is pinned at 0.500 (SD 0.0004 over 100 permutations). It falls inside the pre-registered 0.47–0.53 acceptance range only because the readout is degenerate under shuffled labels, so that check does not validate the HRV readout. That readout is checked instead by the exact reproduction of the 0.721 baseline. The encoder permutation controls are not degenerate: single-class predictions occurred in 0.1–5.3 % of permuted fold fits (trained encoders) and 0.2–0.5 % (seed-1 copies).

**Table 7b. Every pre-registered readout and task. WESAD, 15 subjects, chest ECG (one lead); target: stress versus non-stress (binary; chance 0.50) or baseline / stress / amusement (3-class; chance 0.333); analysis unit: subject (leave-one-subject-out; mean of per-subject balanced accuracy). Nested C: chosen inside each training fold from {0.001, 0.01, 0.1, 1, 10} by subject-grouped inner cross-validation.**

| Representation | Binary, C = 1 (primary) | Binary, nested C | 3-class, C = 1 | 3-class, nested C |
|---|---|---|---|---|
| HRV (HR, SDNN, RMSSD; single detector) | 0.721 | 0.719 | 0.485 | 0.485 |
| HR only | 0.709 | 0.708 | 0.476 | 0.476 |
| HRV, five-detector ensemble peaks | 0.716 | 0.716 | 0.486 | 0.485 |
| SimCLR | 0.681 | 0.737 | 0.420 | 0.490 |
| ECGFounder | 0.724 | 0.734 | 0.491 | 0.488 |
| DeepECG-SSL | 0.744 | 0.777 | 0.473 | 0.515 |
| Untrained SimCLR architecture (5-seed mean) | 0.681 | 0.749 | 0.486 | 0.535 |
| Untrained ECGFounder architecture (5-seed mean) | 0.712 | 0.739 | 0.499 | 0.528 |
| Untrained DeepECG-SSL architecture (5-seed mean) | 0.784 | 0.779 | 0.544 | 0.541 |

Nested-C seed means (binary, seeds 1–5): SimCLR architecture 0.751, 0.747, 0.756, 0.740, 0.753; ECGFounder 0.741, 0.730, 0.736, 0.734, 0.754; DeepECG-SSL 0.776, 0.789, 0.771, 0.767, 0.790. Under nested C the seed-range condition is met by no encoder. Subjects above own untrained copies (SimCLR / ECGFounder / DeepECG-SSL): binary nested C 6 / 6 / 8; 3-class C = 1 5 / 7 / 5; 3-class nested C 5 / 7 / 7 (binary C = 1: 9 / 8 / 7, Table 7).

**Table 7c. Hypothesis tests under the secondary readouts and task (descriptive; the decision uses binary, C = 1). WESAD, 15 subjects, chest ECG (one lead); analysis unit: subject; exact two-sided Wilcoxon over subjects, zero differences dropped; Holm within each family of three.**

| Readout / task | Encoder | H2 vs own untrained: W+/W− ($n$); raw $p$; Holm $p$ | H1 vs HRV: W+/W− ($n$); raw $p$; Holm $p$ | H1 Hodges–Lehmann [exact 95 % CI] |
|---|---|---|---|---|
| Binary, nested C | SimCLR | 45/60 (14); 0.670; 1.000 | 73/47 (15); 0.489; 0.977 | +0.016 [−0.027, +0.062] |
| | ECGFounder | 42/49 (13); 0.839; 1.000 | 61/44 (14); 0.626; 0.977 | +0.014 [−0.052, +0.077] |
| | DeepECG-SSL | 62/58 (15); 0.934; 1.000 | 83/37 (15); 0.208; 0.623 | +0.060 [−0.019, +0.129] |
| 3-class, C = 1 | SimCLR | 30/90 (15); 0.095; 0.189 | 26/94 (15); 0.055; 0.166 | −0.059 [−0.131, +0.003] |
| | ECGFounder | 56/64 (15); 0.847; 0.847 | 69/51 (15); 0.639; 1.000 | +0.017 [−0.054, +0.077] |
| | DeepECG-SSL | 23/97 (15); 0.035; 0.106 | 69/51 (15); 0.639; 1.000 | +0.017 [−0.091, +0.064] |
| 3-class, nested C | SimCLR | 31/89 (15); 0.107; 0.321 | 67/53 (15); 0.720; 1.000 | +0.006 [−0.029, +0.042] |

| Readout / task | Encoder | H2 vs own untrained: W+/W− ($n$); raw $p$; Holm $p$ | H1 vs HRV: W+/W− ($n$); raw $p$; Holm $p$ | H1 Hodges–Lehmann [exact 95 % CI] |
|---|---|---|---|---|
| | ECGFounder | 41/79 (15); 0.303; 0.606 | 64/56 (15); 0.847; 1.000 | +0.013 [−0.067, +0.076] |
| | DeepECG-SSL | 51/69 (15); 0.639; 0.639 | 78/42 (15); 0.330; 0.991 | +0.047 [−0.046, +0.107] |

W+ is the rank sum over subjects in which the trained encoder scores higher (than its untrained copies for H2, than HRV for H1). Under the nested-C readout every trained encoder’s mean lies below the mean of its own untrained copies (Table 7b), and in all six 3-class H2 tests the trained encoder’s W− exceeds its W+; none of these is significant after Holm correction (smallest: DeepECG-SSL, 3-class, raw $p = 0.035$, Holm 0.106).

**Table 7d. Per-subject balanced accuracy, primary readout. WESAD, 15 subjects, chest ECG (one lead); target: stress versus non-stress (binary; chance 0.50); readout: logistic regression, C = 1; unit: one held-out subject per row (leave-one-subject-out). Untrained columns are the per-subject mean over seeds 1–5.**

| Subject | HRV | HR only | SimCLR | ECGFounder | DeepECG-SSL | Untrained SimCLR | Untrained ECGFounder | Untrained DeepECG-SSL |
|---|---|---|---|---|---|---|---|---|
| S2 | 0.507 | 0.497 | 0.511 | 0.507 | 0.534 | 0.451 | 0.419 | 0.781 |
| S3 | 0.714 | 0.690 | 0.635 | 0.611 | 0.897 | 0.660 | 0.690 | 0.743 |
| S4 | 0.548 | 0.524 | 0.613 | 0.548 | 0.661 | 0.523 | 0.648 | 0.674 |
| S5 | 0.679 | 0.683 | 0.571 | 0.516 | 0.532 | 0.576 | 0.563 | 0.821 |
| S6 | 0.525 | 0.500 | 0.525 | 0.523 | 0.500 | 0.516 | 0.641 | 0.678 |
| S7 | 0.684 | 0.619 | 0.500 | 0.852 | 1.000 | 0.652 | 0.694 | 0.940 |
| S8 | 0.805 | 0.765 | 0.641 | 0.985 | 0.918 | 0.939 | 0.909 | 0.738 |
| S9 | 0.522 | 0.498 | 0.486 | 0.540 | 0.500 | 0.487 | 0.502 | 0.432 |
| S10 | 0.619 | 0.612 | 0.544 | 0.613 | 0.546 | 0.529 | 0.726 | 0.739 |
| S11 | 0.990 | 0.993 | 0.997 | 0.961 | 0.977 | 0.907 | 0.964 | 0.921 |
| S13 | 0.819 | 0.823 | 0.729 | 0.782 | 0.831 | 0.600 | 0.551 | 0.869 |
| S14 | 0.986 | 0.992 | 0.955 | 0.985 | 0.985 | 0.949 | 0.932 | 0.909 |
| S15 | 0.530 | 0.536 | 0.595 | 0.584 | 0.515 | 0.525 | 0.509 | 0.547 |
| S16 | 0.987 | 0.980 | 0.924 | 0.885 | 0.780 | 0.939 | 0.975 | 0.996 |
| S17 | 0.904 | 0.917 | 0.986 | 0.967 | 0.987 | 0.960 | 0.958 | 0.977 |
| **Mean** | **0.721** | **0.709** | **0.681** | **0.724** | **0.744** | **0.681** | **0.712** | **0.784** |

Because WESAD’s chest recording has **one ECG lead**, this analysis cannot test channel instability; it tests only whether the readouts carry a reliably labelled stress state, and whether that state is learned. It therefore bears on §R1.2 and on the companion paper’s null, not on §R1–R1.5.

# Discussion

**The primary finding is a measurement property, not a biological one — and it is broader than deep learning. The headline figures combine two things: dependence on**

**which electrode pair fills one input slot, and transfer from the device and sampling rate on which the readout was fitted; heads fitted on the same device are much more stable for heart rate (§R1.3).** Across electrode pairs recorded from the same person at the same instant, a frozen encoder’s output varies by a median of 10 of 40 scale points, disagreeing with itself 90 % as much as it discriminates between people (Table 1; 96 % on the 43 recordings of Table 2b), and under the nested model only 4 % of its variance is attributed to stable differences between women (Table 1b). Conventional HRV indices on uncleaned beat series were in the same range (SDNN 77 %, RMSSD 88 %). Most of that, however, was missed beats: under the pre-specified gap rule they fall to 36 % and 64 %. Two things are therefore true at once. **Instability scales with how finely a measure depends on beat-to-beat detail**, and RMSSD remains substantially unstable even after cleaning, with a CI reaching past 100 %. Yet a learned perceived-stress readout is not shown to be more stable than conventional HRV. On this checkpoint it is less stable than cleaned SDNN, though its exact position is one checkpoint’s and is not identified (see below). Gross heart rate measured from cleaned beats is stable at 8 %. A channel-stability claim about HRV needs both the detector and the rr-cleaning rule stated.

That said, a learned readout does add instability of its own. In this checkpoint the encoder reads heart rate at $R^2 = 0.53$. Yet its heart-rate output disagrees across channels more than twice as much as heart rate measured directly: 26 % against 8 % with the correct filter and cleaning, and 40 % against 17 % under the mis-specified filter without cleaning. The direction, though not the factor, holds in all 30 trained encoders of §R1.5. Its immediate consequence for the literature is that a paper reporting one quality-selected channel is reporting one draw from the distribution in Table 2, whose range here spans −0.095 to +0.307. We would suggest that multi-channel acquisitions report the spread, and that single-channel acquisitions acknowledge they cannot.

**Neither a post-hoc nor a training-time remedy removed the instability.** No quality measure was associated with the spread (§R1.4). A pre-registered energy (minAction) regulariser reorganised the representation — more localised principal directions in 17 of 17 seed pairs at $\lambda \geq 1\ \%$, and higher threshold-free modularity in 19 of 20, on a measure selected post hoc that does not meet its own qualification rule in the analysed run — yet improved neither channel agreement on the perceived-stress readout (confirmatory 3/6 pairs, $p = 0.84$) nor, on a heart-rate readout that demonstrably carries its target, transfer or cross-channel agreement (§R1.5). Representation structure and readout stability are separable here, so a structural property of an encoder is not, by itself, evidence that its readouts will be stable.

**Performance is the wrong instrument for representation claims, and the audit shows why.** If linear projection onto the pruned HRV panel removes at most about one-sixth of a representation’s variance (§R2), then “the embedding outperformed HRV features” is not evidence that it encodes variability better; the two are largely describing different things. If an untrained network of the same architecture already sits at CKA 0.50–0.54 from the trained encoders (§R3), then a modest performance advantage over a random control is weak evidence of useful pretraining; on acute stress (§R7) no trained encoder significantly exceeded untrained copies of its own architecture, and the untrained DeepECG-SSL architecture scored higher, though not significantly, than the trained one. And if the AUC added over HRV ranges from +0.099 to −0.176 across encoders and signal sources (§R4), a single headline number conceals the thing worth knowing.

**Three practices follow, each cheap.** First, **report a matched-tensor count for every pretrained checkpoint**, and compare an output statistic against a deliberately random-initialised copy. Without either check, a failed load can go undetected for months (§M3). Second, **fit every projection inside the training fold**; a full-sample projection lets the test fold shape what is removed (§R5). Third, **calibrate maxima against the distribution of the maximum** (§M9): the same number is one-sided $p = 0.0112$ as a per-test result and $p = 0.583$ once the search is priced in.

**Causal intervention on representations is feasible and should displace correlational attribution.** Surrogate construction with explicit round-trip and identity checks (§R6) lets one ask what an axis responds to rather than what it correlates with, at the cost of a few hundred CPU-hours. Two earlier surrogate designs failed these checks — one was an identity by construction, the other retained the original timing in a static residual — which shows that the checks are necessary.

**No habitus measure was significantly associated with the instability; a positive control built from habitus is inconclusive.** A score that is reproducible for a woman at a given electrode across fifteen weeks yet varies by about 10 of 40 points between electrodes is what a stable, lead-geometry-dependent property would look like, and in the companion cohort the same representation predicts body-mass index (BMI) at $r = +0.302$ (n 144). We therefore tested habitus directly, in both cohorts.

In the **single-channel cohort** antenatal morphometry is available for 163 of 171 enrolled women, and matches **144 of the 144** participants of the duplicate-free analysis set, so this test is not conditioned on follow-up completion. The readout’s association with habitus is nominal and unstable: BMI $\rho = +0.214$ (raw $p = 0.010$; Holm 0.060), current weight +0.204 (raw 0.014; Holm 0.071), pre-pregnancy BMI +0.123 (0.142), pre-pregnancy weight +0.125 (0.138), height +0.007 (0.936), maternal age −0.019 (0.821). Nothing survives Holm correction over the six tests. The BMI association is also fragile to which six women are excluded: before the duplicated recordings were removed (n 150) it was $\rho = +0.098$ ($p = 0.233$), and dropping six randomly chosen non-duplicate women instead gives $\rho$ from −0.017 to +0.189, with $p < 0.05$ in 15 % of draws.

The **control is the informative part**. Habitus is a genuine correlate of the *target* in this cohort: PSS-10 tracks pre-pregnancy BMI at $\rho = +0.272$ ($p = 0.001$), BMI at +0.249 (0.003) and current weight at +0.237 (0.004), all at $n \approx 144$. A readout that genuinely tracked PSS-10 should inherit some part of an association this size. At n 144 the readout gives $\rho = +0.214$ against +0.249 for the same measure in the same women, which would be consistent with partial inheritance, but that association does not survive Holm correction and moved from +0.098 to +0.214 on the removal of six women. This **positive control is therefore inconclusive**: it neither shows that the readout fails it nor that it passes.

In the **multi-channel cohort** (21 women, 42 recordings; readout fitted on the n 144 set) the channel-mean prediction tracks body mass nominally — pre-pregnancy weight $\rho = +0.473$ (raw $p = 0.030$; Holm 0.183), current weight +0.469 (raw 0.032; Holm 0.183), BMI +0.438 (raw 0.047; Holm 0.189), pre-pregnancy BMI +0.420 (raw 0.058; Holm 0.189) — and not height (+0.194) or age (+0.026). Nothing survives Holm over the six tests. With the readout fitted at n 150 the same four were trends only ($\rho$ +0.353 to +0.424, raw $p$ 0.056–0.117), so these associations, like the single-channel ones, move with which six women are dropped. With about seven times the sample size the single-channel cohort shows the corresponding BMI and weight associations only nominally (raw $p$ 0.010–0.014, not surviving Holm, and fragile; above), so these trends are neither confirmed nor excluded.

The **channel spread** shows no habitus relationship in the multi-channel cohort, the only one with several channels: BMI $\rho = +0.081$ ($p = 0.729$), current weight +0.172 (0.456), pre-pregnancy weight +0.113 (0.626); pre-pregnancy BMI +0.047 (0.840), height +0.334 (0.139), maternal age +0.230 (0.316), none surviving Holm (lowest 0.833). **None of the tested habitus measures showed a statistically significant association with channel spread in these 21 women; the analysis does not identify an explanation, and it is too small to exclude one.**

Twenty-one correlations were computed: six readout and three target correlations in the single-channel cohort, and six readout and six spread correlations in the multi-channel cohort. The three target–habitus associations in the single-channel cohort survive Holm correction within their family; none of the readout or spread correlations survives in either cohort (the closest is the single-channel readout–BMI association, raw $p = 0.010$, Holm 0.060). All are reported above.

**What the audit does not settle.** The within-person axis is where the outcome’s variance actually lies in this cohort — the reference instrument’s longitudinal ICC(3,1) of 0.159 places about five-sixths of its variance within women, as true change, measurement error or both — and every analysis here, like essentially all of this literature, evaluates the between-person axis. With two timepoints per woman we could not separate within-person tracking from noise and shared drift. The change in the quality-selected channel’s prediction between visits correlates with the change in PSS-10 at $r = +0.462$ (nearest-in-time score; raw permutation $p = 0.016$) and +0.472 (original timepoint; raw $p = 0.014$), and partialling out the change in gestational age does not remove it (+0.541, +0.472). But this is one of ten channel × label combinations searched; the best of them, +0.502, has a max-statistic $p$ of 0.103 against a null that keeps every woman’s drift and breaks only the pairing, and direction agreement (70 % and 82 %) does not exceed that null’s maximum (median 75 %, max-statistic $p$ 0.254). The secondary arm preprocessed as FELICITy 1 gives +0.456 (raw $p$ 0.019) and max-statistic $p$ 0.154. Two timepoints per woman, a post hoc analysis and a search over ten combinations leave this unresolved. That axis needs a design with paired recordings at every administration of the target instrument, and it remains the most promising untested direction.

**Single checkpoints cannot rank encoders on this endpoint.** Training seed alone moved the channel endpoint as far as any difference between arms or $\lambda$: one recipe re-run under nine seeds gives mean within-recording SD from 3.4 to 5.6 and within ÷ between ratios from 44 % to 80 % (§R1.6). Every encoder in §R1–R1.3 is a single checkpoint, and pretrained foundation models are normally available only as one. Comparisons between encoders on channel stability — ECGFounder at 90 % against the production SimCLR at 64 %, or the learned readout’s position relative to SDNN and RMSSD in Table 2b, which the filter specification alone moved by 20 points — are therefore not interpretable, and we draw no conclusion from them. The qualitative finding is unaffected: in all 30 trained encoders scored, channel disagreement was at least two-fifths of between-recording spread. Seed-level replication should be a reporting requirement for any claim that one encoder is more channel-stable than another, and the same applies to the effective-dimensionality ordering of §R3a, which within one recipe is seed-stable but moves more than three-fold with the recipe.

**Limitations.** Both cohorts come from a single tertiary centre, precluding generalisation and fairness analysis. The stability analysis rests on 22 women with three channels; the direction and magnitude of the instability should be replicated on a larger multi-channel cohort before the specific figures are relied upon. The readouts were fitted on a different recorder and sampling rate, with the same electrode geometry; within-device heads (§R1.3) show that part of the heart-rate readout’s channel instability is this shift, so the cross-cohort figures combine channel and device effects. The untrained control contributes a single row to Table 5. The dissociation in §R6 is one-sided. Linear CKA can understate nonlinear correspondence; kernel CKA and rank RSA (§M3c) give the same ordering of encoder pairs. All representations are frozen; we did not fine-tune, so these results bound what frozen pretrained features offer, not what the architectures could achieve with task-specific training. Finally, the outcome family here is a self-report instrument with low longitudinal consistency (ICC(3,1) 0.159; absolute agreement 0.118) whose occasion-level reliability these data do not identify, and the audit tools should be re-applied to a target of established reliability before the content conclusions are treated as general. The pre-registered acute-stress analysis on WESAD (§R7, §M12) is one such target, but it has 15 subjects, cannot test channel instability (its chest recording has one lead), and leaves the comparison with HRV unresolved. On it, no trained encoder significantly exceeded untrained copies of its own architecture, so the acute-stress content of those freshly fitted WESAD readouts could not be attributed to pretraining. The energy-regulariser test (§R1.5) used one architecture, a contrastive objective, 20-epoch encoders and single-channel training data, so it does not exclude that a different training-time intervention — for example, one exposed to channel variation — would help.

# Methods

## M1 Cohorts

**FELICITy 1** (representation audit): 150 participant IDs with usable ECG, of which three pairs (91/92, 110/111, 117/118) carry byte-identical recordings with different questionnaire data; the duplicate-free analysis set is **144 women**. Simultaneous maternal, fetal and abdominal ECG, Monica AN-24 at 900 Hz, single tertiary centre. **FELICITy 2** (stability analysis): 22 women, 44 recordings, Bittium Faros 360 at 1000 Hz with **three simultaneous ECG channels** per recording, two visits per woman at median gestational age at recording 20.1 and 34.9 weeks; the cohort is a prenatal yoga trial (Mayer et al., 2025). The companion paper uses FELICITy 2 for a cross-device evaluation, in which device, cohort, design and recording conditions differ together; here it serves only as the multi-channel substrate.

## M2 Representations

Four frozen representations of maternal ECG:

| Label | Architecture | Pretraining corpus |
| --- | --- | --- |
| SimCLR (Chen et al., 2020) | 1-D ResNet-34, contrastive (normalised temperature-scaled cross-entropy, NT-Xent; $\tau = 0.5$, batch 64) | in-house, this cohort’s domain |
| DeepECG-SSL (Nolin-Lapalme et al., 2025; also called HeartWise, and we use DeepECG-SSL throughout) | wav2vec 2.0 + contrastive multi-segment coding (CMSC) transformer, 90.4 M parameters | 1.4 M ECGs |
| ECGFounder (Li et al., 2025) | RegNet-style 1-D CNN (Net1D), 1024-dim features | ~10 M 12-lead ECGs |
| untrained control | identical to DeepECG-SSL, random initialisation | none |

All arms share one participant-level fold definition. Every fitted step — scaling, principal component analysis (PCA), feature selection, collinearity pruning, residualisation, thresholds — is fitted **inside the training fold only**. One exception has since been identified: the DeepECG-SSL input scalar was computed once over the whole dataset, test participants included. It was believed not to affect the features; §M12 shows that it does. Recomputing it inside each training fold (fold factors 0.9 % below to 3.6 % above the original) and re-extracting the features left the FELICITy 1 maternal arm’s participant-level AUC at 0.570 (fold mean; pooled 0.573 before, 0.572 after), so the original features are used throughout. The SimCLR encoder was pretrained, without labels, on FELICITy 1 recordings that include the participants later held out in readout folds: readouts are participant-held-out, but its representation learning is transductive. In FELICITy 2 each Faros channel enters the lead-II slot of the 12-lead ECGFounder, with the other eleven leads zero. The three channels are different electrode pairs in the electrode geometry of the Monica AN-24 used in FELICITy 1 (Mayer et al., 2025), so §R1 tests whether a readout tolerates substituting one lead geometry for another in a fixed input slot, which is how single-lead recordings are usually given to 12-lead encoders; it does not test the model in its native 12-lead configuration.

## M3 Checkpoint verification is a correctness requirement

`load_state_dict(..., strict=False)` exists to tolerate a *partial* load, and will just as willingly tolerate a *total* one. A re-implemented architecture whose layer names differ from the published checkpoint transfers **zero** tensors, raises no exception, and allows the calling code to log success.

This failure occurred in an earlier version of the present pipeline: an ECGFounder pathway built on a 161-tensor re-implementation matched **0 of the official 509 tensors** and returned randomly initialised embeddings for months. It escaped detection because random convolutional features on physiological signals are genuinely informative — the untrained network recovered heart rate at $r \approx 0.80$ and outperformed a labelled random control, so no downstream metric looked anomalous. Correctly loaded (507 of 509 tensors; the two absent are the classification head, dropped by design), the same model gained only **3.1 AUC points** (n 144) over its random counterpart on the primary task.

We therefore report a matched-tensor count for every pretrained encoder, and recommend this as standard practice. A count alone is necessary but not sufficient: an output statistic should also be compared against a deliberately random-initialised copy, because the count can pass while the loaded weights are the wrong ones.

## M3b Beat detection and extraction completeness

R-peak detection uses the hrv-omnibus ProMAC **ensemble**: five detectors (`wfdb` gqrs and XQRS; NeuroKit2 (Makowski et al., 2021) `neurokit`, `pantompkins1985`, `hamilton2002`) with a peak accepted on agreement of at least three within tolerance. This matters, although the available comparison is confounded: a 10-metric HRV arm on single-detector peaks scored AUC 0.328 on the same folds, and the 100-metric panel on ensemble peaks 0.487 (FELICITy 1, n 144). The two arms differ in panel size as well as in detector, so the gap cannot be attributed to beat detection alone; it does show that **a reported bound on “conventional HRV” is uninterpretable unless the beat-detection pipeline and the metric set are both stated**. In these recordings gqrs placed a median 33 % of its peaks within the 50 ms voting window of a NeuroKit2 peak (over-detecting 1.66-fold), so in practice most consensus beats rest on three or four of the other detectors.

Two software defects in that package were identified during this work and have been corrected. With wfdb ≥ 4, XQRS failed without warning because of a renamed attribute, reducing the ensemble to four detectors and its vote threshold from three to two; with all five detectors restored, SDNN channel-instability from 45 % to 77 % and RMSSD from 62 % to 88 %, so the degraded ensemble had understated the effect. A reported retention percentage divided a beat count by a sample count and was not a retention ratio. The package now warns whenever the ensemble degrades.

**A third error was in our own preprocessing: the FELICITy 2 band-pass filter was normalised for the wrong sampling rate.** The FELICITy 2 channel scripts designed a 3rd-order Butterworth 0.5–40 Hz filter normalised for 256 Hz. They then applied it to the native 1000 Hz signal *before* resampling, so the effective pass-band was about 1.95–156 Hz. All results use a filter designed at the rate it is applied; the mis-specified design is reported as a sensitivity analysis in Table 2b.

- On beat-derived HRV the specification changes little: SDNN 77 → 76 %, RMSSD 88 → 88 %, as detected.
- On the encoder readouts it is material: the heart-rate readout is 26 % rather than 40 %, and the perceived-stress readout 96 % rather than 76 %, with its mean prediction 18.57 rather than 11.20 points.

Table 1, Figure 1, the variance decomposition of §R1.1a, the channel sweep of §R1.1b, the test–retest of §R1.2, the within-woman analysis and the gestational-age check were computed under a second pre-registered protocol (dated 21 October 2026); their per-channel predictions equal those of Table 2b. Under the mis-specified filter the perceived-stress readout’s within ÷ between ratio on all 44 recordings is 72 % rather than 90 %, the channel share of variance 83.9 % rather than 95.8 %, and the max-statistic $p$ of the channel sweep 0.143 rather than 0.583. The segment array used in §R1.5 uses the correct filter.

**Train–test preprocessing match.** The readout head is fitted on FELICITy 1 inputs that were not preprocessed like FELICITy 2. We verified the preprocessing actually applied to each cohort. FELICITy 1 used SAVER-extracted maternal ECG at 1 kHz, resampled in the Fourier domain to 256 Hz and then filtered with a 4th-order 0.5–45 Hz Butterworth. It was z-scored per recording with the mean and SD of the central 95 % of samples, which leaves a full-signal SD of 2.66 at the median, and windows were kept only if their spectral power share below 40 Hz was at least 0.5. FELICITy 2 is filtered 3rd-order 0.5–40 Hz at the native rate, polyphase-resampled and plainly z-scored per channel, with no window exclusion. Window length, slicing into the encoder (the ECGFounder path reads the 2,560 signal columns correctly) and the encoder input are identical. A pre-registered secondary arm preprocessed FELICITy 2 exactly as FELICITy 1. It changed the ratio by −0.021 and the channel share by −0.030, both inside the pre-specified 0.10 margin, so the headline does not depend on the mismatch. The signal source (extracted vs directly recorded maternal ECG) cannot be matched and remains a difference between cohorts.

Completeness is then quantified three ways (Table 2c). Retained ÷ detected measures artefact rejection only and presumes complete detection. We therefore also estimate how many beats *should* have been present: against the channel’s own median RR over its duration, which detects dropout without external norms; and against expected heart rate (HR) for gestational age (GA), fitted within this cohort from each recording’s highest-SQI channel (HR = 78.3 + 0.09 × GA weeks, $n = 43$) rather than from a literature norm, because the recording files carry no maternal age (age comes from the separate study spreadsheet used in §M10) and sex is constant.

## M3c Nonlinear HRV indices and nonlinear similarity (post hoc)

Both additions are post hoc: they were specified after Table 2b and the linear CKA results (Table 4) had been seen, and before any of their values was computed. They are reported as descriptive, with every variant. Nonlinear HRV: on the retained rr of each channel, concatenated in order (the series SDNN uses), with at least 100 intervals, we computed sample entropy ($m = 2$, $r = 0.2 \times SD$; NeuroKit2), DFA $\alpha1$ (scales 4–16 beats, non-overlapping windows; NeuroKit2) and the entropy rate with a k-nearest-neighbour estimator ($k = 5$, embedding dimension 1, on the z-scored series; github.com/nbgarnier/entropy, commit 44c812e). Ratio, unit of analysis and bootstrap are those of Table 2b, under the primary and the uncleaned rule. Concatenating retained rr across a removed interval joins non-adjacent beats, which affects sample entropy and DFA more than SDNN. Peaks and cleaning masks were recomputed with the Table 2b code in a newer software environment: 15 of 528 SDNN and RMSSD values, on 4 of 132 channels, differ from the Table 2b run by at most 0.44 %, and no ratio changes at three decimals. Nonlinear similarity: beside linear CKA (§M5) we computed kernel CKA with a Gaussian kernel at bandwidths of 0.5, 1 and 2 × the median pairwise distance, and rank representational similarity analysis (RSA; Spearman correlation between the two Euclidean distance matrices), on the same participant-aggregated embeddings, before and after HRV removal (§M6).

## M3d Per-lead centring and within-device readouts (post hoc)

Both analyses are post hoc; they were specified before any of their values was computed. Centring: each channel’s mean prediction, over the cohort or over the other women, was subtracted before the nested decomposition of §R1.1a (reliability terms as in Shrout & Fleiss, 1979; Koo & Li, 2016). As a sensitivity analysis, a REML linear mixed model (random intercept for woman, variance component for visit within woman, channel as a fixed effect) was fitted; uncentred, this model sits at the boundary and does not converge, so the ANOVA estimator, with negative components set to zero, is kept there. Within-device readouts: the ECGFounder window embeddings of every channel were recomputed and averaged per channel-recording; they reproduce the per-channel predictions of §R1 to within $2 \times 10^{-5}$ points. Ridge heads were fitted leaving one woman out, with scaling inside the fold, either pooled across channels or one per channel, at $\alpha = 1$ or with $\alpha$ chosen by an inner leave-one-woman-out over $10^{-1}$–$10^{5}$. Targets: PSS-10, gestational age, and heart rate measured from the signal. Every variant is reported as a range in §R1.3; CIs are woman-cluster bootstraps over the fixed out-of-fold predictions. Equivalence bounds for the WESAD and energy-regulariser results (§R7, §R1.5) are also post hoc, with margins fixed before they were computed: ±0.05 balanced accuracy, ±1 PSS-10 point, and ±1 and ±5 bpm. Each uses the exact Hodges–Lehmann interval at 90 % (achieved coverage 0.90–0.91), computed with the procedure that gave the 95 % intervals, which it reproduced exactly.

## M4 Adaptive collinearity pruning, threshold-free

HRV panels are highly redundant and a fixed correlation cut-off is an arbitrary analyst choice that invites selection. We cluster metrics by correlation distance ($1 - |r|$, average linkage) and set the number of clusters to the **participation ratio** of the correlation matrix’s eigenspectrum,

$$k = (\Sigma\lambda)^2 / \Sigma\lambda^2 ,$$

retaining each cluster’s medoid. k is the participation ratio rounded to the nearest integer and bounded between 2 and the number of metrics. No threshold is selected; $k$ adapts to the cohort and is refitted within each training fold. A 95-metric HRV panel has **effective rank 4–5** under this measure — a fact that bears directly on how embedding-versus-HRV comparisons should be interpreted.

## M5 Linear CKA

Linear centred kernel alignment (Kornblith et al., 2019) computed pairwise over participant-aggregated embeddings, before and after HRV removal (§M6). CKA is invariant to orthogonal transformation and isotropic scaling, so it compares representational geometry rather than coordinates. Kernel CKA and rank RSA were added post hoc (§M3c). Normalised orthogonal Procrustes similarity is 1 − min over orthogonal R of $\|AR - B\|_F$, after centring both matrices, scaling each to unit Frobenius norm, projecting both onto their top $k = \min(d_A, d_B)$ principal components and rescaling; it ranges from −1 to 1, with 1 for representations identical up to rotation. Mutual 10-nearest-neighbour overlap is the mean Jaccard overlap of each participant’s ten nearest neighbours in the two representations.

## M6 HAOS: HRV-adversarial orthogonal subspace

Each embedding is residualised against the pruned HRV panel **inside the training fold**, and both CKA and the downstream prediction are recomputed on the remainder. Fold-internal residualisation is not a refinement but a correctness condition: a full-sample projection lets the test participants shape what is removed (§R5).

## M7 Incremental validity

“What does the representation add?” is a nested model comparison, not a subtraction. We compare a pruned-HRV model against HRV + embedding on identical folds and report the difference in AUC.

## M8 Causal intervention by interval-wise time warping

To test whether a representation axis *responds to* RR variability rather than merely correlating with it, we construct surrogates from the real recordings: each RR interval is resampled to a target length, which also changes the duration of the waveform components within each interval; morphology is therefore not held fixed. Three gates:

- **Round-trip:** warping then un-warping must recover the original. Median $r = 0.992$ (minimum 0.965). An earlier static-residual design failed this gate and was discarded.
- **Identity:** a $k = 1$ warp must be the identity. Median $r = 0.99995$.
- **Amplitude control:** scaling amplitude instead of timing must not move the variability axis.

R-peak detection uses the ensemble of §M3b.

## M9 Statistical treatment of searched spaces

Where a result is the maximum over a searched space — channel criteria, label variants, subsets — we calibrate it against the distribution of the **maximum** under permutation, not against a per-test null. Labels are permuted in blocks over participants, preserving nesting. Where a direction-agreement statistic is used, the permutation preserves both marginal distributions so that shared drift cannot masquerade as tracking.

## M10 Body-habitus analysis

Maternal morphometry — age at study entry, height, weight and BMI at entry, and pre-pregnancy weight and BMI — was read from the antenatal dataset of each cohort. For the single-channel cohort this is the full enrolment file (171 patient codes, morphometry present in 162–163), which matches all 144 participants of the duplicate-free analysis set. A value of zero in the pre-pregnancy BMI field is a missing-data code and was read as missing, not as zero.

Associations are Spearman correlations at the participant level, computed against the participant mean of the out-of-fold prediction; out-of-fold predictions were regenerated under participant-level GroupKFold because the stored cross-validation files retain only summaries. Multiplicity is handled by Holm correction within each family of six readout tests. The target-versus-habitus correlations are reported as a positive control: they establish that habitus is recoverable from these women at this sample size, which is the reference against which the readout’s own habitus association is read.

## M11 Energy-regularised (minAction) encoder (pre-registered)

**Pre-registration and timing.** The protocol was written on 2026-10-05 after the first training runs had been launched but before any checkpoint existed or any endpoint had been computed, and was extended by dated addenda, each dated before the data it governs were computed. The protocol and Addenda 1–5 were first committed to version control together on 7 October 2026, after the confirmatory result, so for them the dates are the authors’ records; later addenda were committed as written; statistics added after some results were seen are labelled exploratory.

**Design.** Two arms identical in architecture (1-D ResNet, block layout [3, 4, 6, 3], 1088-dim multilayer features), data (the 41,552 FELICITy 1 maternal segments, 10 s at 256 Hz, left after removing the six duplicate-recording IDs; 43,164 in the preliminary run), augmentation stream, optimiser (Adam, $10^{-3}$), batch (128), epochs (20) and seed, differing in one term: plain, $L$ = NT-Xent ($\tau = 0.1$); energy, $L$ = NT-Xent + $\lambda E$ with $E$ = mean pooled $\text{activation}^2$ + mean $|W|$. The two arms of a seed trained concurrently. This recipe differs from the production SimCLR of §M2 ($\tau$, batch, epochs); the production checkpoint was scored on the identical pipeline as a reference.

**$\lambda$ calibration rule.** $\lambda$ was not tuned against any endpoint. It was set once per seed so that $\lambda E$ equals a fixed fraction of NT-Xent at initialisation: 10 % for the primary grid (seeds 0–4), and 0.3 %, 1 % and 3 % for an exploratory ladder (seeds 0–2).

**Seeds and confirmatory test. In the preliminary run,** the ladder’s $\lambda$ = 1 % rung (3/3 seeds lower within-recording SD) was noticed after evaluation and was therefore treated as a hypothesis, not a result. It was locked as one directional hypothesis — energy at $\lambda$ = 1 % lowers within-recording SD — and tested on six fresh seeds (3–8) with code frozen by checksum, before training began. With six pairs an exact two-sided Wilcoxon reaches $p < 0.05$ only at 6/6, so the rule was: confirmed only if 6/6; ties within the measured reproducibility (0.002 SD) count against. No confirmatory seed was excluded; one 3 % ladder run interrupted by a power failure was repeated with the identical command.

**Endpoints.** Readout per arm × seed: encoder frozen → features → ridge regression ($\alpha = 1$) fitted on FELICITy 1 only → applied unchanged to every channel of every FELICITy 2 recording. *Channel endpoint* (PSS-10): within-recording SD = mean over the 44 recordings of the population SD across the three channels; between SD and ratio as in Table 1, with the same cached quality-selected channel for every arm. The ratio was the initial primary endpoint; it was replaced by within-recording SD before the confirmatory test, because in the grid and ladder it moved without within-recording SD moving; this change followed seen results. *Heart-rate readout* (declared before any label was computed): segment heart rate from NeuroKit2 R-peaks (valid if ≥ 6 peaks, 40–180 bpm and interquartile range/median of the RR intervals < 0.2); FELICITy 2 truth per time-aligned window = heart rate of the quality-selected channel, with a pre-specified check on cross-channel label agreement (median ≤ 3 bpm; observed 0.34); positive-control criterion FELICITy 1 out-of-fold $r \geq 0.5$; transfer error = MAE of the selected channel; cross-channel SD = mean window-level SD of the three channels’ predictions. Primary heart-rate comparison: $\lambda$ = 1 %, nine pairs, Bonferroni $\alpha = 0.025$ for each of these two. An untrained encoder of the same architecture (3 seeds) is the reference against which transfer is read. Every trained checkpoint was loaded with strict matching (220 tensors).

**Structural measures and the modularity measure-selection rule.** Subject-level participation ratio ($n = 144$, comparable to §R3a); units per principal component, the eigenvalue-weighted effective number of units carrying each component (lower = more localised; column-shuffle null); and modularity of the unit–unit |correlation| graph on a 10,000-segment FELICITy 1 subsample. The originally declared modularity statistic,

Newman $Q$ (Newman, 2006) on the top 5 % of edges, fell to near its null in 4 of 29 runs of the preliminary run. Before any alternative was computed we fixed a qualification rule: a measure qualifies only if (a) its plain-versus-energy direction is the same at every edge fraction from 2 % to 20 %, or it is threshold-free, and (b) its value is not explained by the number of graph components (the connected components of the graph that keeps the top 5 % of |correlation| edges, after removing zero-variance units and isolated nodes) ($|\text{Spearman } \rho| < 0.5$ across runs); the threshold-free measure is preferred if it qualifies, and if none qualifies no modularity claim is made. Only Louvain (Blondel et al., 2008) $Q$ on the complete weighted graph ($Q_{\text{full}}$, $\rho = +0.27$) qualified; its own plain-versus-energy direction was not inspected before it was selected. Thresholded $Q$ values are not interpreted. In the analysed run $Q_{\text{full}}$ is kept as the measure (no re-selection), but it fails criterion (b) ($\rho = +0.55$) and no candidate qualifies (§R1.5).

**Statistics.** Paired by seed, exact two-sided Wilcoxon signed-rank, no pooling across $\lambda$. With three pairs per ladder rung the smallest attainable $p$ is 0.25 and with five it is 0.0625, so those comparisons are read for direction only. Two choices followed seen results and are labelled post hoc: replacement of the ratio as primary endpoint and of the modularity measure.

**Analysis set and reproduction check (pre-registered). A protocol committed to version control before any output existed fixed the analysis set. All 29 encoders reported were trained with the commands and seeds of the preliminary run** on the 41,552 FELICITy 1 segments left after removing the six duplicate-recording IDs (145 IDs, including one without PSS-10; SSL training is label-free). Every readout was refitted on the 144 analysed participants. FELICITy 2 was re-segmented with the band-pass designed at the native sampling rate (§M3b). The cached channel selection, every design and every decision rule were unchanged. A reproduction check ran the original pipeline on the original checkpoints and inputs and matched every stored value (evaluator within 0.0013 SD; labels, heart-rate readout, $Q_{\text{full}}$ and the functional follow-up’s robustness, selectivity and sparsity measures exactly) before any new value was read. Inference energy, a physical measurement, was re-measured only. The production SimCLR and the untrained encoders were not retrained.

**Follow-up on functional correlates (pre-registered).** A second protocol (dated 8 October 2026), locked in version control before any of its analyses, applied three tests (robustness to unit loss, heart-rate selectivity of unit communities, inference energy) to the same 29 encoders, with folds grouped by participant and every fitted step inside the training fold; its results are summarised in §R1.5.

## M12 WESAD external positive control (pre-registered)

**Pre-registration and record.** The protocol (dated 8 October 2026) was committed before any encoder of this study, trained or randomly initialised, had been run on WESAD; the analysis script was written afterwards and ran every stage unchanged. One deviation, documented before any encoder readout existed, is described below.

**Data and unit.** WESAD (Schmidt et al., 2018) chest RespiBAN ECG, 700 Hz, 3rd-order zero-phase Butterworth 0.5–40 Hz, resampled to 256 Hz, z-scored per subject, cut into non-overlapping 10-s windows lying wholly inside one condition (baseline, stress, amusement; close to the preprocessing of Sarkar & Etemad, 2022): 3,265 windows from 15 subjects, the same windows as the HRV baseline. The per-subject z-score uses each subject’s whole unlabelled recording, including the held-out subject’s; it is label-free but transductive. The unit of analysis is the subject: leave-one-subject-out, 15 folds, each training set 14 subjects (3,041–3,056 windows), each test set one subject (209–224 windows); disjointness was asserted and logged in every fold.

**Representations and input specification.** Eighteen encoders: the three trained encoders of §M2 and five randomly initialised copies (seeds 1–5) of each of their three architectures. The DeepECG-SSL copies are the paper’s untrained control (§M2, §R3b); the SimCLR and ECGFounder copies give each trained encoder an untrained distribution of its own architecture. Every encoder’s native input is a 10-s window, so nothing was cropped or padded; resampling used `scipy.signal.resample_poly`. SimCLR: 2,560 samples at 256 Hz, one channel; pooled layer 1–4 activations plus projection (1,088 dimensions). ECGFounder (12-lead Net1D): 5,000 samples at 500 Hz in the lead-II slot, other leads zero; penultimate features (1,024). DeepECG-SSL: 2,500 samples at 250 Hz in the lead-II slot, other leads zero; final-layer output mean-pooled over time (768); input multiplied by a spectral scalar computed in each fold from 2,000 windows of the 14 training subjects only (0.1451–0.1485 across folds), the same scalar for the five random copies.

**Checkpoint verification** (in the extracting process, before any readout): checkpoint md5 against the pre-registered value; SimCLR loaded with `strict=True`, 220 of 220 tensors (16.8 M parameters); ECGFounder 507 of 509 tensors, the two missing being exactly the classification head, none unexpected (30.7 M); DeepECG-SSL 207 of 207 encoder tensors, 8 pretraining-head tensors dropped by design (90.4 M); three named tensors per encoder read back from the device and equal to the checkpoint; and linear CKA between each trained encoder’s features and those of its seed-1 random copy, with a stop rule at 0.95 — observed 0.218 (SimCLR), 0.581 (ECGFounder) and 0.377 (DeepECG-SSL). All checks passed.

**Deviation (documented before any readout).** The protocol required DeepECG-SSL features at 1× and 2× the input scale to agree within 1e-4, on the premise that the first GroupNorm makes the network scale-invariant. They did not (maximum difference 0.081 of the maximum feature): the GroupNorm epsilon (1e-5) is not negligible against the small temporal variance of many first-layer channels at these input amplitudes. The check was therefore reported as a diagnostic; all other checks were applied as specified. **Consequence for §M2:** the FELICITy DeepECG-SSL arm used one scalar computed on the whole dataset, test participants included, and that scalar is now known to change the features. Fitted inside each training fold instead, it left the FELICITy 1 maternal arm’s participant-level AUC at 0.570 (§M2).

**Readout.** Standardisation and L2 logistic regression ($C = 1$, lbfgs, no class weighting), both fitted on the 14 training subjects only: the readout that produced the HRV baseline, so that rows differ only in the feature set. No feature selection, PCA or layer choice. Secondary readout: C chosen inside each training fold from {0.001, 0.01, 0.1, 1, 10} by subject-grouped inner 5-fold cross-validation. Primary task: stress versus non-stress; secondary: baseline / stress / amusement. Metric: balanced accuracy on each held-out subject, then the mean over 15. All outer fits converged. HRV (HR, SDNN, RMSSD) uses NeuroKit2 0.2.13’s single `neurokit` detector, not the ensemble of §M3b, to stay identical to the earlier baseline; the present pipeline reproduced that baseline’s 15 per-subject values exactly. HRV on five-detector ensemble peaks is a declared secondary row (94.4 % of windows valid) and never replaces the baseline.

**Tests and multiplicity.** Exact two-sided Wilcoxon signed-rank over the 15 subjects, by full enumeration, zero differences dropped. Primary family (H2 × 3): each trained encoder against the per-subject mean of its five untrained copies, Holm. Secondary family (H1 × 3): each trained encoder against HRV, Holm, with the Hodges–Lehmann difference and its exact 95 % CI. An encoder counts as carrying stress beyond its untrained copies only if its H2 is Holm-significant, its mean exceeds the highest of its five seed means, and its mean exceeds the 95th percentile of its own label-permutation distribution. Outcome classes and the wording each implies were fixed in the pre-registration’s decision table (§R7 reports the outcome observed). The untrained-control comparison with HRV, and all nested-C and 3-class tests, are descriptive. Untrained seeds: five per architecture (1–5).

**Controls.** Within-subject label permutation in every training fold (class proportions per subject kept, test labels untouched), 100 permutations, for the three trained encoders, their seed-1 copies and HRV; the mean over permutations had to lie in 0.47–0.53 (all seven passed; the HRV pass is degenerate, §R7). A representation with single-class predictions for more than 3 of 15 held-out subjects would have been reported as degenerate (none was; at most 2/15). WESAD’s chest recording has one ECG lead, so no channel endpoint is defined.

# Ethics approval

FELICITy 1 was approved by the Committee of Ethical Principles for Medical Research at the Technical University of Munich (registration number 151/16S) and registered at ClinicalTrials.gov (NCT03389178). FELICITy 2 was approved by the same committee (protocol 2022-86-S-SR, 6 September 2022) and registered in the German Clinical Trials Register (DRKS00037529). Both studies were conducted in accordance with the Declaration of Helsinki, and all participants provided written informed consent. This report is a secondary analysis of both cohorts. WESAD is a public, de-identified dataset used under its terms of use.

# Data availability

Raw ECG from both cohorts, and the per-recording derived outputs underlying every table and figure, are available from the corresponding author under a data-use agreement, subject to the consent obtained at enrolment. WESAD (Schmidt et al., 2018), used in §R7, is publicly available from its authors.

# Code availability

The analysis code is not publicly released at this time: parts of it are the subject of pending patent applications (see Competing interests). The pre-registration documents of this study, including those whose results were null or reversed, were registered on the Open Science Framework (OSF) on 13 November 2026 under embargo until 13 November 2028 (time-stamped protocols kept in the authors’ version-control repository before the analyses they govern, except where a document states otherwise); until the embargo ends they are available from the corresponding author on request, and the code is available for verification on reasonable request under a confidentiality agreement. Methods specify each procedure, including the similarity, axis and graph definitions, in the detail we judged needed for re-implementation. ECGFounder and DeepECG-SSL were used with their authors’ public checkpoints; the weights of the SimCLR encoders trained here are withheld (third-party intellectual property). Figure and table values are generated from run outputs by script, not typed in.

# Author contributions

M.G.F. and S.M.L. conceived and designed the study. S.M.L., M.J.E.M., C.B., P.Z. and C.Z. collected the FELICITy 1 and FELICITy 2 data. M.G.F. developed the deep-learning framework and performed the analyses. M.C.A. contributed to interpretation of the fetal autonomic findings. M.G.F. drafted the manuscript with input from S.M.L. All authors critically revised the manuscript, approved the final version, and agree to be accountable for all aspects of the work.

# Competing interests

M.G.F. holds patents on fetal monitoring, is named on a pending US provisional patent application relating to ECG-derived stress assessment, and holds equity in pregnancy-health start-ups. That provisional application was filed before the analyses reported here and in the companion paper were completed; its claims rest in part on internal performance figures that the companion paper shows do not hold under participant-level splitting, and it is disclosed here for completeness. M.G.F. is also named on a US provisional patent application (filed October 2026) on signal-quality assessment of multi-channel ECG that draws on the channel-disagreement observations reported here. All other authors declare no competing interests.

# Funding

This work was supported by a Hans Fischer Senior Fellowship from the Institute for Advanced Study, Technical University of Munich (IAS-TUM), awarded to M.C.A.; by funds from the Department of Obstetrics and Gynaecology, TUM University Hospital, Technical University of Munich, to S.M.L.; and by the Canadian Institutes of Health Research (CIHR; grant number 123489) to M.G.F. The funders had no role in study design, data collection and analysis, decision to publish, or preparation of the manuscript.

# Acknowledgements

The authors thank the participants of the FELICITy study for their contribution to this research, and the clinical staff at the Department of Obstetrics and Gynaecology, TUM University Hospital, Technical University of Munich, for their assistance with data collection.